\documentclass[10pt]{article}

\usepackage[a4paper,top=2cm,bottom=2cm,left=3cm,right=3cm,marginparwidth=1.75cm]{geometry}
\usepackage[T1]{fontenc}
\usepackage{lmodern}
\usepackage{amsmath,amssymb,amsthm}
\usepackage{tikz-cd}
\usepackage{graphicx}
\usepackage[section]{placeins}
\graphicspath{{figure/}{./}}

\usepackage{enumitem, relsize}
\usepackage{booktabs,array,tabularx}
\usepackage{authblk}
\usepackage{xcolor}
\usepackage{hyperref}
\hypersetup{hidelinks,pdftitle={Hopfion models and controlled homotopies via generalized fold maps},pdfauthor={Yuta Nozaki, Darian Hall, Ivan I. Smalyukh, Yuya Koda}}
\theoremstyle{plain}
\newtheorem{theorem}{Theorem}[section]
\newtheorem{lemma}[theorem]{Lemma}
\newtheorem{proposition}[theorem]{Proposition}

\theoremstyle{definition}

\newtheorem{example}[theorem]{Example}

\theoremstyle{remark}
\newtheorem{remark}[theorem]{Remark}
\numberwithin{equation}{section}
\newcommand{\CC}{\mathbb C}
\newcommand{\RR}{\mathbb R}
\newcommand{\ZZ}{\mathbb Z}
\newcommand{\PP}{\mathbb P}
\newcommand{\id}{\mathrm{id}}
\newcommand{\Int}{\operatorname{Int}}
\newcommand{\Lk}{\mathrm{Lk}}
\newcommand{\rank}{\operatorname{rank}}
\title{Hopfion models and controlled homotopies via generalized fold maps}
\author[1,2]{Yuta Nozaki}
\author[3]{Darian Hall}
\author[2,3,4,5,*]{Ivan I. Smalyukh}
\author[2,6,*]{Yuya Koda}
\affil[1]{\footnotesize Department of Mathematics, Faculty of Science, Hokkaido University, Sapporo 060-0810, Japan}
\affil[2]{\footnotesize International Institute for Sustainability with Knotted Chiral Meta Matter (WPI-SKCM$^2$), Hiroshima University, 1-3-1 Kagamiyama, Higashi-Hiroshima, Hiroshima 739-8531, Japan}
\affil[3]{\footnotesize Department of Physics and Chemical Physics Program, University of Colorado, Boulder, CO 80309, USA}
\affil[4]{\footnotesize Department of Electrical, Computer, and Energy Engineering, Materials Science and Engineering Program, University of Colorado, Boulder, CO 80309, USA}
\affil[5]{\footnotesize Renewable and Sustainable Energy Institute, National Renewable Energy Laboratory, University of Colorado, Boulder, CO 80309, USA}
\affil[6]{\footnotesize Department of Mathematics, Hiyoshi Campus, Keio University, Yokohama 223-8521, Japan}
\affil[*]{\footnotesize Correspondings authors \texttt{Ivan.Smalyukh@colorado.edu,koda@keio.jp}}

\date{}

\begin{document}

\maketitle

\begin{abstract}
Experimental and numerical studies of Hopfions reveal diverse preimage-link structures that are not determined by the Hopf invariant alone.
We investigate these structures from a global differential-topological viewpoint, using fold and multi-fold singularities and Stein factorizations of smooth maps from $S^3$ to $S^2$ to describe how their fibres are organized and reconnect over the target sphere.
Guided by observed configurations, we construct concrete mathematical models and develop natural generalizations exhibiting different preimage structures at fixed Hopf invariant.
We further construct controlled homotopies between selected models, explicitly tracking changes in their singular-value sets and fibre connectivity, including through prescribed nongeneric stages.
This approach complements energy-based studies of Hopfions and suggests further configurations for experimental and numerical exploration.
\end{abstract}

\section{Introduction}
\label{sec:introduction}

Experimental and numerical studies of Hopfions in liquid crystals and magnetic materials reveal a variety of linked preimage configurations, including composite structures and solitons with broken axial symmetry~\cite{AS17,TAS18,TS18,HKNS202X}.
A preimage consists of the spatial points at which the order parameter has a chosen orientation.
Its topology can change as this orientation varies, and different Hopfions can have different preimage structures even when their Hopf invariants agree.
Electric switching can also transform one of such configurations into another while preserving this invariant~\cite{TAS18,HKNS202X}.
These observations pose a concrete theoretical modelling problem.
How can distinct reconstructed preimage patterns be described by a common mathematical framework, and how can the corresponding models be related by explicit deformations?

This paper has two closely related aims.
The first is to propose geometrically natural models for several experimentally and numerically observed preimage configurations and to develop systematic generalizations of them.
Building on the generalized-fold-map framework of our earlier work~\cite{NHSK26}, we extend its starting models and introduce further constructions motivated by more complex reconstructed preimages.
The second is to construct \emph{controlled homotopies} between these models, preserving the Hopf invariant while explicitly describing changes in their fibres and singular values.
We use differential topology to connect these two tasks, extending a collection of individual models into families of configurations together with transformations between them.

\begin{figure}[htbp]
\centering
\includegraphics[width=1\textwidth]
{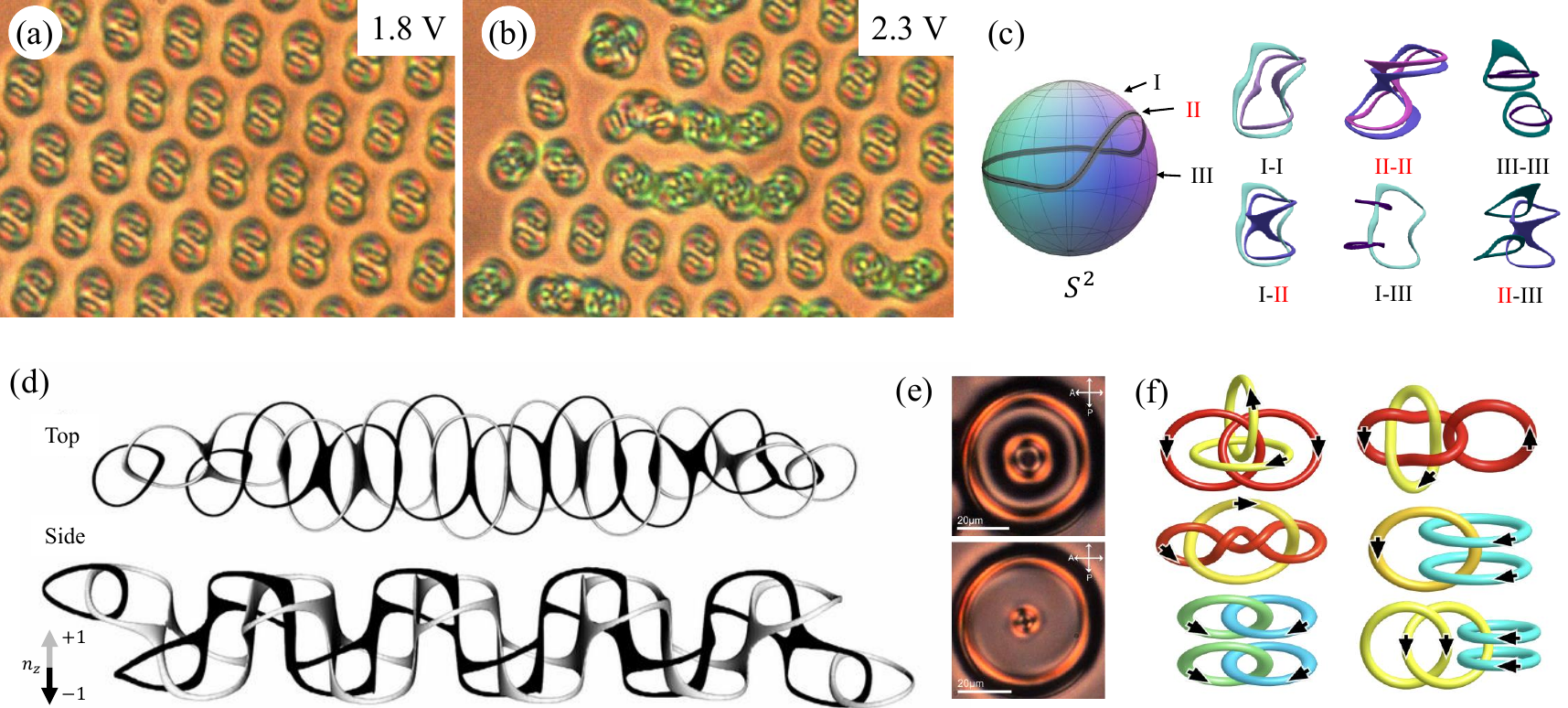}
\caption{
Experimentally realized and numerically modeled complex
high-index hopfions.
(a,b) Lattice of heliknoton-type hopfions
in a helical background of a chiral nematic liquid crystal,
driven to hybridize from
(a) a periodic crystal lattice of individual
elementary hopfions into
(b) dimers and multi-hopfion chains,
as described for similar systems
in~\cite{HTKS26}.
The voltages applied to the sample before and after
inducing hybridization are marked on the images,
and crossed polarizers are parallel to the image edges.
(c) Director order-parameter space $S^2$
showing the northern (I) and southern (III) hemispheres
separated by the boundary region (II) associated with
preimage relinking~\cite{HKNS202X}.
Coloured isosurfaces correspond to linking pairs of
preimages from the regions I, II, and III on $S^2$.
(d) Hybridized chain of 10 heliknoton-type
hopfions visualized via their northern-pole
($n_z=+1$, white) and southern-pole
($n_z=-1$, black) preimages~\cite{HKNS202X,HTKS26}.
(e) Polarizing optical micrographs obtained
between two crossed polarizers (white double arrows),
showing $Q=-2$ hopfions in a chiral liquid crystal sample
confined by surfaces with perpendicular boundary conditions~\cite{TAS18}.
The applied voltages are $0\,\mathrm{V}$ (top) and
$3.6\,\mathrm{V}$ (bottom).
(f) Corresponding diversity of preimage linking
obtained by analysing experimental and numerical data.
The three distinct colours correspond to three subspaces
of the $S^2$ order-parameter space of the vectorized
director field with distinct single preimage types. 
The three distinct colours correspond to three subspaces
of the $S^2$ order-parameter space of the vectorized
director field with distinct single preimage types.
For details of the experimental system and imaging
techniques, see~\cite{TAS18}.}
\label{fig:RoyalSocietyFig_11_25_2026_DH}
\end{figure}

Hopfions are marvels of mathematical physics ~\cite{FaddeevNature97,SutcliffeRMP18} that frequently appear in theoretical models in fields ranging from particle physics to cosmology to condensed matter physics ~\cite{LukyanchukNC20,SmalyukhRPP20,FosterPRD11,WuLCR22,SutcliffeRMP18,SutcliffeNM17,ShnirBook18,HTKS26}. Within the last decade or so, energy-minimizing stable structures of hopfions have been studied experimentally (often concurrently with experiment-guiding computational modelling and analyses) in condensed matter systems like liquid crystals~\cite{ChenPRL13,AS17,TaiScience19,BupathyPRR26,TaiNC22,HTKS26}, magnetic colloids ~\cite{TAS18,AckermanNM17,TaiNC22,ZhangPRL15,SutcliffeNM17}, and solid-state magnets ~\cite{SutcliffeRMP18,KnapmanPRB25,TaiPRL18,YuAM23,KasaiPRB26,VoinescuPRL20,LiNM26,ShajuAPL26,TaiScience19}. While most of the experimentally and numerically studied hopfions had elementary Hopf index equal unity, several studies reported Hopf solitons with larger Hopf indices, including of the order of 20 ~\cite{AS17,TAS18,TS18,HKNS202X,AckermanNM17,TaiScience19,HTKS26}, often revealing diverse types of preimage structures and linking that are of interest for our current work. Briefly summarizing the most simple types of relevant observations, Figure~\ref{fig:RoyalSocietyFig_11_25_2026_DH} shows examples of
the experimental and numerical configurations that
motivate the mathematical models developed below. The hopfions within a helical background (also called ``heliknotons'') of a chiral nematic liquid crystal are shown to have particle-like properties, as evidenced by their robust crystalline assembly in Figure~1(a). Changing the applied voltage prompts their fusion seen in Figure~1(b). In-depth analysis reveals that the net Hopf index is conserved during the electrically driven fusion process, yielding diverse types of individual preimage geometries and their linking combinations, Figure~1(c). The fusion process can involve increasingly larger numbers of individual hopfions, resulting in the formation of configurations with large hopf indices and preimage linking numbers. Interestingly, this behaviour of the heliknoton-type hopfions embedded in the thick samples with helical background and confining surfaces with in-plane boundary conditions also has experimental analogues in samples with perpendicular boundary conditions, where concentrically nested multihopfions also display
complex combinations of preimage linking
(Figure~\ref{fig:RoyalSocietyFig_11_25_2026_DH}(e,f)). This behaviour depends on applied voltage magnitude and cell confinement conditions, providing a means of experimental continuous morphing of structures that preserve the Hopf index invariants but exhibit transformations of preimage geometries and subspaces of the order parameter space corresponding to them.

These constructions complement, rather than replace, energetic descriptions of Hopfions.
In the Skyrme--Faddeev model, rational-map constructions provide initial fields for numerical energy minimization~\cite{Sut07}, and elastic-rod models give a reduced geometric description derived from the field energy~\cite{HSS11}.
In liquid crystals, free-energy modelling and detailed preimage analysis already provide complementary information about soliton structure~\cite{AS17,TAS18}.
Our contribution builds on this interplay by constructing global smooth maps adapted to reconstructed preimage patterns, extending their defining constructions, and specifying transformations between the resulting models.
The organizing data are the regular fibres, singular fibres, and their arrangement over the entire order-parameter sphere, rather than a particular energy functional.

Our models are smooth maps $f \colon  S^3\to S^2$, where $S^3$ is an idealization of compactified physical space and $S^2$ describes a unit-vector order parameter or a vectorized nematic director.
For a regular value $y\in S^2$, the preimage $f^{-1}(y)$ is a link, called a regular fibre.
With orientations fixed, the Hopf invariant is
\[
Q(f)=\Lk\bigl(f^{-1}(y),f^{-1}(z)\bigr)
\]
for distinct regular values $y,z\in S^2$.
This integer determines the homotopy class of $f$ (see \cite{Ste49}), but not the link type of each fibre or how the total linking is distributed among components.
A model of the observed structure must therefore describe more than its charge.
It must also specify how the preimages fit together as the chosen orientation ranges over the target sphere.

The generalized-fold-map framework introduced in~\cite{NHSK26} addresses this global organization through the singular fibres of a smooth map.
Within a connected region of regular values, the fibre link type is unchanged.
Crossing a singular-value curve can instead cause preimage loops to merge, split, or reconnect.
Indefinite folds and their higher-order analogues, called multi-fold singularities, provide local models for these events~\cite{Sae04,NHSK26}.
They are singularities of the differential, not defects at which the physical field becomes undefined.
The \emph{Stein factorization}, obtained by collapsing each connected component of every fibre to a point, records how the fibre components fit together over the target.
Together with the embeddings and oriented linking of fibres in $S^3$, it relates local reconnections to the global structure of a configuration.

The correspondence with observations begins with the generalized Hopf maps $\varphi_n$ of~\cite{NHSK26}, recalled in Section~\ref{subsec:review-generalized-Hopf}.
These maps were motivated by
the preimage-relinking structure illustrated
in Figure~\ref{fig:RoyalSocietyFig_11_25_2026_DH}(c).
For $n\geq2$, a single circle of indefinite $n$-fold singularities separates a target region with one fibre component from a region with $n$ components.
Their preimage configurations provide the basic models from which the constructions in this paper proceed.

Motivated by composite configurations, we consider
the $n$-fold concatenation of the Hopf fibration
$\varphi_1$ for $n\geq2$.
Extending the pinch construction of~\cite[Section~4.1]{NHSK26},
we define the continuous pinch representative
$\varphi_n^{\mathrm{pin}}$ and its smooth concatenation
$\varphi_n^*$ using $n$ disjoint balls
(Sections~\ref{subsec:pinch}--\ref{subsec:ball-concatenation}).
We then construct explicit homotopies relating these
representatives to the generalized Hopf map $\varphi_n$,
tracking the changes in their singular-value sets,
Stein factorizations, and preimages
(Section~\ref{subsec:explicit-homotopies}).

The broken-axial-symmetry
preimage configurations illustrated in
Figure~\ref{fig:RoyalSocietyFig_11_25_2026_DH}(f)
motivated the modified order-two map
$\widehat\varphi_2$ in~\cite{NHSK26}.
We review its construction with the required boundary corrections and generalize it to $\widehat\varphi_{n,k}$ for independent integers $n,k\geq2$.
The resulting map has Hopf invariant $n$ and a $k$-component key-chain link as a regular fibre.
Its three regular-value regions have $k$, $1$, and $n$ fibre components.
Thus a modification originally devised for a particular observed configuration yields a family in which the total charge and the multiplicity of an additional reconnection can vary independently.

More complex reconstructed preimages, such as
those of the heliknoton chain shown in
Figure~\ref{fig:RoyalSocietyFig_11_25_2026_DH}(d),
motivate a further extension.
We replace a fixed height function on a disk with $n$ holes by an admissible periodic family $\mathcal H$ of height functions with the same boundary behaviour.
Their level sets determine the fibres, and their saddle points determine the reconnections.
The maps $\varphi_n^{\mathcal H}$ retain Hopf invariant $n$ while allowing singular-value curves to intersect or coincide.
This construction provides models in which the reconnection pattern varies with direction in the target sphere.
For the specific family studied here, we describe the singular-value set, the Stein factorization, and the preimage configurations, including their oriented link types, in Example~\ref{ex:proposed-height-family}.

The switching observations and preimage configurations illustrated in Figure~\ref{fig:RoyalSocietyFig_11_25_2026_DH}(e,f)
motivate, in particular, a comparison between
a concatenation of two Hopf fibrations and $\varphi_2$, using the corresponding positive-charge models.
Equality of Hopf invariants guarantees that such maps are homotopic, but does not describe what happens to their preimages during a deformation.
We construct homotopies for which the singular values and changes in fibre connectivity can be followed explicitly.
The principal comparisons are summarized by
\begin{equation}
\vcenter{
\hbox{
\begin{tikzcd}[column sep=1.4em,row sep=0.7em]
&&& \widehat\varphi_{n,k} \\
\varphi_n^{\mathrm{pin}}
  \arrow[r] &
\varphi_n^*
  \arrow[r] &
\varphi_n \arrow[ur] \arrow[dr] & \\
&&& \varphi_n^{\mathcal H}
\end{tikzcd}
}}
\label{eq:summary}
\end{equation}
Here $n\geq2$ and $k\geq2$.
The lower branch is constructed for $n\geq3$
and the particular family of
Example~\ref{ex:height-family},
with the choices specified by
(\ref{hom:height-family}) in
Section~\ref{subsec:explicit-homotopies}.
The first two maps are
the continuous $n$-fold pinch representative
and the smooth concatenation of $n$ Hopf fibrations,
respectively.
The first arrow is a continuous homotopy that is
smooth at positive times, and the remaining arrows
are smooth homotopies.
Every map in the diagram has Hopf invariant $n$.


The resulting picture brings experiment-guided models, their natural generalizations, and charge-preserving transformations into a common differential-topological framework.
It offers a way to compare configurations through component numbers, oriented link types, linking data, and reconnection patterns, and to propose further configurations for experimental and numerical exploration.
The constructions separate this topological organization from the material-dependent questions of energetic stability and dynamical accessibility.


Section~\ref{sec:preliminaries} introduces the basic
models and methodological approaches used throughout
the paper.
Section~\ref{sec:modified} develops modified generalized
Hopf maps and discusses their preimage configurations.
Section~\ref{sec:homotopies} studies smooth concatenations
and controlled homotopies, describing the changes in
singular values, Stein factorizations, and preimages.

\section{Basic models and methodological approaches}
\label{sec:preliminaries}

This section introduces the basic models and the
differential-topological methods used throughout the paper.
We describe fibre reconnections by indefinite multi-fold
singularities, record fibre connectivity by Stein factorizations,
and use regular caps and their boundary data
to assemble smooth maps.
\subsection{Conventions and indefinite multi-fold singularities}
\label{subsec:conventions}

\begin{figure}[htbp]
\centering
\includegraphics[width=0.8\textwidth]{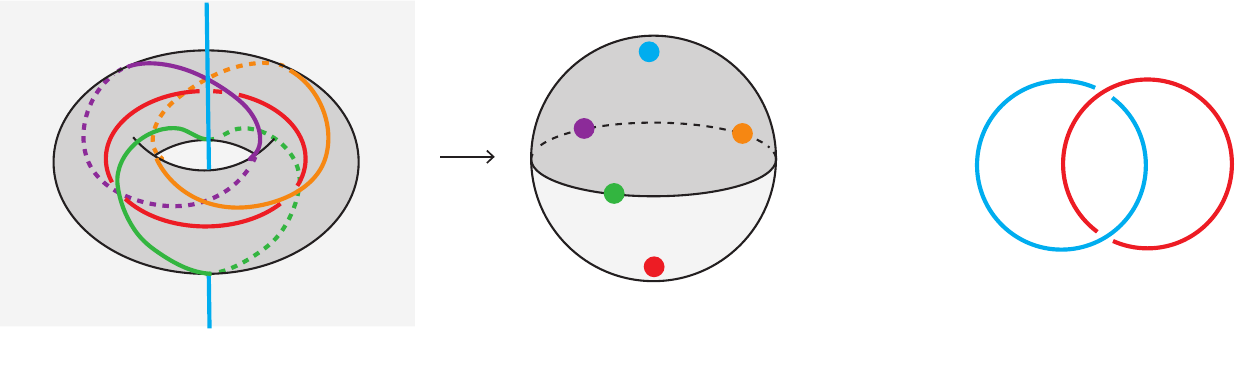}
\begin{picture}(400,0)(0,0)
\put(140,0){(a)}
\put(333,0){(b)}

\put(154,83){$\varphi_1$}
\put(82,14){$S^3$}
\put(205,14){$S^2$}
\put(308,27){the Hopf link}
\end{picture}
\caption{(a) The Hopf fibration $\varphi_1$. 
(b) The preimage of two
distinct points in $S^2$ under $\varphi_1$.}
\label{fig:Hopf_fibration_link}
\end{figure}

We regard $D^2=\{z\in\CC\mid |z|\leq1\}$ and $S^1=\partial D^2$ as subspaces of $\CC$, and $S^3$ as the unit sphere in $\CC^2$.
Identifying $S^2$ with $\CC\PP^1$, the Hopf fibration $\varphi_1  \colon  S^3 \to S^2$ is defined by $\varphi_1(z_1,z_2)=(z_1:z_2)$.
We also use the realization $S^2\subset\RR^3$ with coordinates $(\sin\alpha\cos\theta,\sin\alpha\sin\theta,\cos\alpha)$, where $0\leq\alpha\leq\pi$.
Then, the \emph{north pole} $x_N=(0,0,1)$ and \emph{south pole} $x_S=(0,0,-1)$ correspond to $(0:1)$ and $(1:0)$, respectively.
Write $E=\{x\in S^2\mid x_3=0\}$ for the \emph{equator}.
Orient $S^3$ as the boundary of the unit ball in $\CC^2$ and $S^2=\CC\PP^1$ by its complex orientation.
In these sphere coordinates, we have
\[
\varphi_1(z_1,z_2)
=\bigl( 2 \mathrm{Re} (z_1\overline{z_2}) , 2\mathrm{Im}(z_1\overline{z_2}),|z_2|^2-|z_1|^2\bigr).
\]
We use $\|x\|$ for the Euclidean norm of a real vector and $|z|$ for the modulus of a complex number.
We write $T(a,b)$ for the \emph{$(a,b)$-torus link}, where $a,b\in\ZZ$ are not both zero.
Note that if $ab\ne0$ and $c=\gcd(|a|,|b|)$, then $T(a,b)$ consists of $c$ parallel copies of the torus knot $T(a/c,b/c)$ on the standard unknotted torus.
For $a\ne0$, both $T(a,0)$ and $T(0,a)$ denote the $|a|$-component unlink.
The preimage of two distinct points under $\varphi_1$ forms a Hopf link (Figure~\ref{fig:Hopf_fibration_link}).

Let $M$ be a closed orientable $3$-manifold and $\Sigma$ a smooth surface.
For a smooth map $f  \colon   M\to \Sigma$, its \emph{singular set} is $S(f)=\{x\in M\mid\rank df_x<2\}$ and its \emph{singular-value set} is $\Delta(f)=f(S(f))$.
For an integer $r\geq2$, put $\omega_r(x,y)=\mathrm{Re}((x+iy)^r)$.
A point $p\in S(f)$ is an \emph{indefinite $r$-fold singularity} if, with respect to suitable local coordinates, $f$ is described as
\begin{equation}
\label{eq:local-model}
(u,x,y)\mapsto
\bigl(u,\omega_r(x,y)\bigr).
\end{equation}
Thus, for $r=2$, this is an ordinary indefinite fold singularity.
Write $\mathcal F_{\mathrm{ind}}(M,\Sigma)$ for the class of maps with only these singularities.
Following~\cite{NHSK26}, such a map is said to be \emph{simple} if $f|_{S(f)}$ is an embedding, and $\mathcal F(M,\Sigma)$ denotes the simple subclass.

\subsection{Stein factorizations and the Hopf invariant}

\begin{figure}[htbp]
\centering
\includegraphics[width=0.4\textwidth]{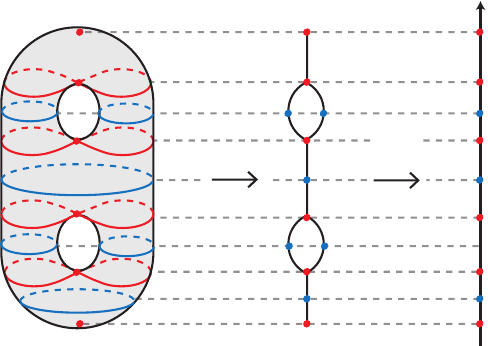}
\begin{picture}(400,0)(0,0)
\put(137,0){$M$}
\put(218,0){$W_f$}
\put(278,0){$N$}
\put(190,76){$q_f$}
\put(250,76){$\overline{f}$}
\end{picture}
\caption{The Stein factorization of a continuous map $f  \colon  M\to N$.}
\label{fig:stein_factorization_toy_model}
\end{figure}

Let $M$ and $N$ be smooth manifolds and let $f  \colon   M\to N$ be a continuous map.
Identify two points of $M$ if they lie in the same connected component of a fibre of $f$.
Let $W_f$ be the quotient under this equivalence relation, and let $q_f  \colon   M\to W_f$ be the quotient map.
There is a unique continuous map $\overline f  \colon   W_f\to N$ such that $f=\overline f\circ q_f$.
This factorization, or $W_f$ itself, is called the \emph{Stein factorization} (Figure~\ref{fig:stein_factorization_toy_model}).

Suppose that $M$ is a closed orientable $3$-manifold and $\Sigma$ is a smooth surface.
For $f\in\mathcal F(M,\Sigma)$, $W_f$ is a $2$-dimensional polyhedron, with one sheet for each fibre component over a disk of regular values~\cite{Sae04,NHSK26}.

Let $f  \colon  S^3\to S^2$ be a smooth map, and let $y,z$ be its distinct regular values.
Orient their preimages by the source and target orientations and define the \emph{Hopf invariant} by
\begin{equation}
\label{eq:hopf-linking}
Q(f)=\Lk\bigl(f^{-1}(y),f^{-1}(z)\bigr).
\end{equation}

It depends only on the homotopy class and induces an isomorphism $\pi_3(S^2)\cong\ZZ$, 
where for the Hopf fibration $\varphi_1$, we have $Q(\varphi_1)=1$. See~\cite{Ste49}.
For smooth maps $\alpha  \colon   S^3\to S^3$ and $\beta  \colon   S^2\to S^2$, we have $Q(f\circ\alpha)=(\deg\alpha)Q(f)$ and $Q(\beta\circ f)=(\deg\beta)^2Q(f)$.
See, for example,~\cite[Section~4.B, Exercise~1]{Hat02}.

A positive frame of $T_yS^2$ lifts through $df$ to a normal framing of $f^{-1}(y)$. 
Let $f^{-1}(y)=K_1\sqcup\cdots\sqcup K_r$, and let $\tau_i$ be the framing coefficient of $K_i$ relative to the preferred longitude. 
Equivalently, $\tau_i = \Lk (K_i, K_i')$, where $K_i'$ is the corresponding component of the preimage of a point sufficiently near $y$. 
Then we can write $Q(f)=\sum_{i=1}^r\tau_i+2\sum_{i<j}\Lk(K_i,K_j)$.

\subsection{Regular caps and their boundary data}

\begin{lemma}
\label{lem:regular-cap}
Let $D \subset S^2$ be a closed disk with a neighbourhood consisting of regular values of a smooth map $f \colon M \to S^2$, where $M$ is a closed $3$-manifold.
Then $f^{-1}(D)\to D$ is a finite disjoint union of product projections $D \times S^1 \to D$.
\end{lemma}

\begin{proof}
Over a slightly larger open disk, $f$ is a proper submersion and hence a fibre bundle by Ehresmann's theorem~\cite[Lemma~9.2]{KMS93}.
The fibre is a compact $1$-manifold, so it is a finite union of circles.
Triviality over a disk gives the assertions.
\end{proof}

\begin{figure}[htbp]
\centering
\includegraphics[width=0.35\textwidth]{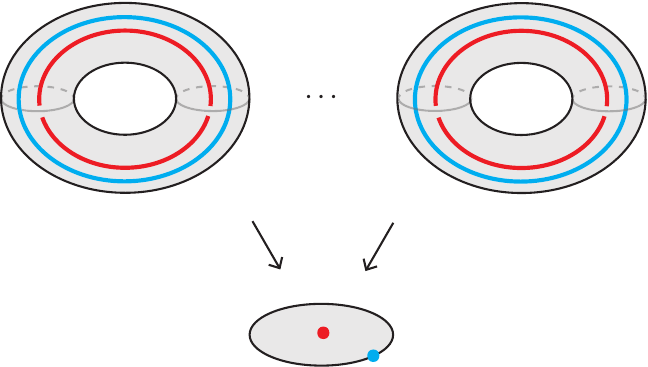}
\caption{A regular cap with disconnected preimage.}
\label{fig:regular_cap}
\end{figure}

For a smooth map $f  \colon  M \to S^2$, we call such a disk in $S^2$ a \emph{regular cap}.
Its preimage may have several solid-torus components. See Figure~\ref{fig:regular_cap}.

A \emph{slope} on a torus is the isotopy class of an essential simple closed curve.
An oriented slope also denotes its primitive homology class.

\begin{lemma}
\label{lem:cap-extension}
Let $\Theta  \colon  T\to S^1$ be a smooth circle bundle on a torus, 
and let $\delta\in H_1(T;\mathbb Z)$ be the homology class
of an oriented fibre.
Suppose that a primitive class $\mu\in H_1(T;\mathbb Z)$
satisfies $\Theta_*(\mu)=1$, where
$\Theta_* \colon  H_1(T;\mathbb Z)\to H_1(S^1;\mathbb Z)
\cong\mathbb Z$ is the induced homomorphism.
Then $\mu$ and $\delta$ have geometric intersection number one.
Filling $T$ by a solid torus with meridian $\mu$ extends $\Theta$ to a map to $D^2$ without singular points.
A prescribed submersion on a collar may be retained if it restricts to $\Theta$ on $T$ and sends the interior side into $D^2$.
\end{lemma}

\begin{proof}
The bundle is trivial because $T$ is orientable.
Choose product coordinates $(u,v)\in S^1\times S^1$ on $T$
such that $\Theta(u,v)=u$.
With respect to the basis of $H_1(T;\mathbb Z)$
determined by these coordinates, we have
$\delta=(0,1)$ up to orientation and
$\mu=(1,j)$ for some integer $j$.
The change $(u,v)\mapsto(u,u^{-j}v)$ preserves $\Theta$ and sends $\mu$ to $(1,0)$, giving the extension $D^2\times S^1\to D^2$.
For the collar assertion, lift the inward radial vector field of the target to put the prescribed map in product form on a smaller collar.
\end{proof}

\subsection{The generalized Hopf maps \texorpdfstring{$\varphi_n$}{varphi-n}}
\label{subsec:review-generalized-Hopf}


The preimage-relinking structure illustrated in
Figure~\ref{fig:RoyalSocietyFig_11_25_2026_DH}(c)
motivates the generalized Hopf maps $\varphi_n$
introduced in~\cite{NHSK26}. 
For $n\geq2$, these maps have Hopf invariant $n$
and a single circle of indefinite $n$-fold singularities,
providing particularly simple examples in
$\mathcal F(S^3,S^2)$.


Choose disjoint closed disks $D_{n,1},\ldots,D_{n,n}\subset\Int D^2$ and put $P_n=D^2\setminus\bigcup_{j=1}^n\Int D_{n,j}$.
Thus $P_n$ is a disk with $n$ holes. (We remark that for $n\geq2$, the radius $\varepsilon_n=\frac12\sin(\pi/n)$ in~\cite{NHSK26} makes adjacent disks tangent.
With the same centers $\frac12e^{2\pi ij/n}$, take $0<\varepsilon_n<\frac12\sin(\pi/n)$ instead.) 
Choose $h_n  \colon   P_n\to[0,1]$ equal to $1$ on the outer boundary and $0$ on every inner boundary, with nonzero normal derivative and dependence only on the normal coordinate on boundary collars.
For $n=1$, it has no critical points.
For $n\geq2$, it has one critical point $p_n$, with local expression $1/2+\omega_n$, where
$\omega_n(x,y)=\mathrm{Re}((x+iy)^n)$.
The level sets below $1/2$ consist of $n$ circles, and those above $1/2$ consist of one circle.

\begin{figure}[htbp]
\centering
\includegraphics[width=0.4\textwidth]{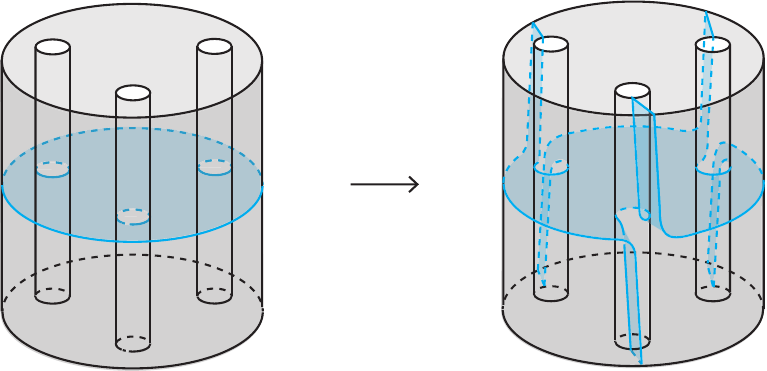}
\begin{picture}(400,0)(0,0)
\put(195,59){$\tau_3$}
\end{picture}
\caption{The annulus-twist map $\tau_3$ on $P_3 \times S^1$.}
\label{fig:tau}
\end{figure}

Choose disjoint arcs $\alpha_{n,j}$ joining the inner boundaries to the outer boundary, and set $A_{n,j}=\alpha_{n,j}\times S^1$.
For an annulus $A=A_{n,j}$, use a neighbourhood $(S^1\times[0,1])\times[0,1]$ in which $A=(S^1\times[0,1])\times\{1/2\}$.
Let $\lambda  \colon  [0,1]\to[0,1]$ be a smooth function, equal to $0$ near $0$ and $1$ near $1$.
Here $s$ denotes the coordinate in the direction transverse to $A$. 
(We remark here that the interpolation in the annulus-twist formula in Section~2.1 of~\cite{NHSK26} must use the transverse variable $s$.) 
Orient the annuli as in~\cite{NHSK26} and set $\tau_n=\tau_{A_{n,n}}\circ\cdots\circ\tau_{A_{n,1}}$. See Figure~\ref{fig:tau}.

Use counterclockwise parameters $e^{i\theta_0}$ on $\partial D^2$ and $e^{i\theta_j}$ on $\partial D_{n,j}$.
Choose representatives preserving the $P_n$ coordinate so that $\tau_n^{-1}$ replaces $e^{it}$ by $e^{i(t+\theta_j)}$ on each inner boundary collar and by $e^{i(t+n\theta_0)}$ on the outer collar.
For $n\geq2$, take its multiplier to be $1$ near $p_n$.

Use the genus-1 Heegaard splitting $S^3=V_-\cup_\phi V_+$, where $V_+= \{ (z_1, z_2) \in S^3 \mid |z_1|\leq|z_2|\}$ and $V_-=\{ (z_1, z_2) \in S^3 \mid |z_1|\geq|z_2|\}$.
Identify both solid tori with $D^2\times S^1$ so that $\phi(e^{i\theta_1},e^{i\theta_2})=(e^{i\theta_2},e^{i\theta_1})$.
The identifications reverse product orientation, and the product longitudes are preferred longitudes in $S^3$.
Regard $P_n\times S^1$ and $D_{n,j}\times S^1$ as subsets of $V_-$.
For every integer $d$, put $f_d(z,w)=zw^d$.
Define $g_0  \colon  [0,1]\times S^1\to S^2$ and $g_\pm  \colon   D^2\to S^2$ by
\[
\begin{aligned}
g_0(t,e^{i\theta})&=\left(\sin\frac{(3-2t)\pi}{4}\cos\theta,
 \sin\frac{(3-2t)\pi}{4}\sin\theta,\cos\frac{(3-2t)\pi}{4}\right),\\
g_+(re^{i\theta})&=\left(\sin\frac{r\pi}{4}\cos\theta,
 \sin\frac{r\pi}{4}\sin\theta,\cos\frac{r\pi}{4}\right),\\
g_-(re^{i\theta})&=\left(\sin\frac{r\pi}{4}\cos\theta,
 \sin\frac{r\pi}{4}\sin\theta,-\cos\frac{r\pi}{4}\right).
\end{aligned}
\]
Then, their images are the annulus 
$\{ (\sin\alpha\cos\theta,\sin\alpha\sin\theta,\cos\alpha) \mid \pi/4\leq\alpha\leq3\pi/4\}$, 
the disk $\{ (\sin\alpha\cos\theta,\sin\alpha\sin\theta,\cos\alpha) \mid \alpha\leq\pi/4\}$, and the disk 
$\{ (\sin\alpha\cos\theta,\sin\alpha\sin\theta,\cos\alpha) \mid \alpha\geq3\pi/4 \}$, respectively.
Choose orientation-preserving coordinates $\eta_{n,j}  \colon   D_{n,j}\to D^2$ with boundary parameter $e^{i\theta_j}$.
For $n\geq2$, define
\[
\varphi_n(x)=
\begin{cases}
(g_+\circ f_n)(x),&x\in V_+,\\
(g_0\circ(h_n\times\id_{S^1})\circ\tau_n^{-1})(x),&x\in P_n\times S^1,\\
(g_-\circ f_1\circ(\eta_{n,j}\times\id_{S^1}))(x),&x\in D_{n,j}\times S^1.
\end{cases}
\]
The formulas agree on an inner boundary because $g_0(0,e^{i(t+\theta_j)})=g_-(e^{i(t+\theta_j)})$, and on $\partial V_+$ because $\phi$ interchanges the angular coordinates.
Choose compatible radial collar coordinates as in Lemma~\ref{lem:cap-extension}.
They then define a smooth map on $S^3$.
We retain the earlier Hopf fibration for $\varphi_1$, and define $\varphi_{-n}(z_1,z_2)=\varphi_n(z_1,\overline{z_2})$ for $n>0$.

\begin{figure}[htbp]
\centering
\includegraphics[width=0.4\textwidth]{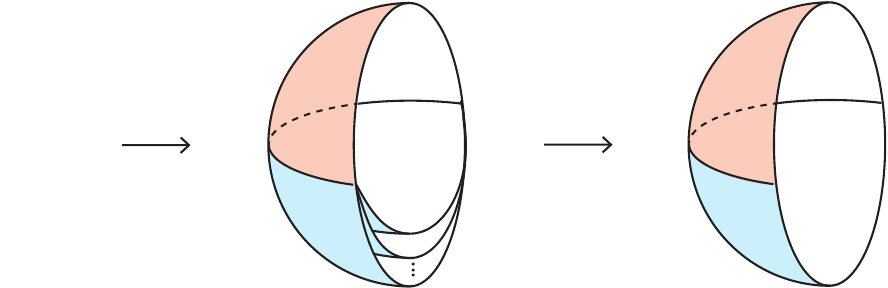}
\begin{picture}(400,0)(0,0)
\put(136,46){$q_{\varphi_n}$}
\put(112,37){$S^3$}
\put(220,46){$\overline{\varphi_n}$}
\put(177,-2){$W_{\varphi_n}$}
\end{picture}
\caption{The Stein factorization of $\varphi_n$.}
\label{fig:stein_factorization_vaphi_n}
\end{figure}

\begin{proposition}[{\cite[Propositions~3.1 and~3.2]{NHSK26}}]
\label{prop:review-varphi-n}
Let $n\geq2$.
The map $\varphi_n$ belongs to $\mathcal F(S^3,S^2)$ and has Hopf invariant $n$.
Its singular set $S(\varphi_n)$ is an unknot of indefinite $n$-fold singularities, and $\Delta(\varphi_n)=E$.
Its Stein factorization $W_{\varphi_n}$ is obtained by
identifying the boundary circles of $n+1$ disks.
Under the induced map
$\overline{\varphi_n} \colon  W_{\varphi_n}\to S^2$,
one disk is mapped homeomorphically onto the closed
northern hemisphere, and each of the other $n$ disks
is mapped homeomorphically onto the closed southern hemisphere,
as shown in Figure~\ref{fig:stein_factorization_vaphi_n}.
\end{proposition}

\begin{example}
Recall that $\Delta(\varphi_n)=E$.
The preimage of a point in the open northern hemisphere is an unknot, while that of a point in the open southern hemisphere is an $n$-component unlink.
For two distinct points $x,y\in S^2$, Figure~\ref{fig:preimage_varphi_n} illustrates 
the six possible configurations of $\varphi_n^{-1}(x)\cup\varphi_n^{-1}(y)$ according to the positions of $x$ and $y$ relative to $E$. (We remark here that Figure~14(vi) of~\cite{NHSK26} contains incorrect over-under information at one crossing.
The corresponding diagram has been corrected here.)  

\begin{figure}[htbp]
\centering
\includegraphics[width=0.8\textwidth]{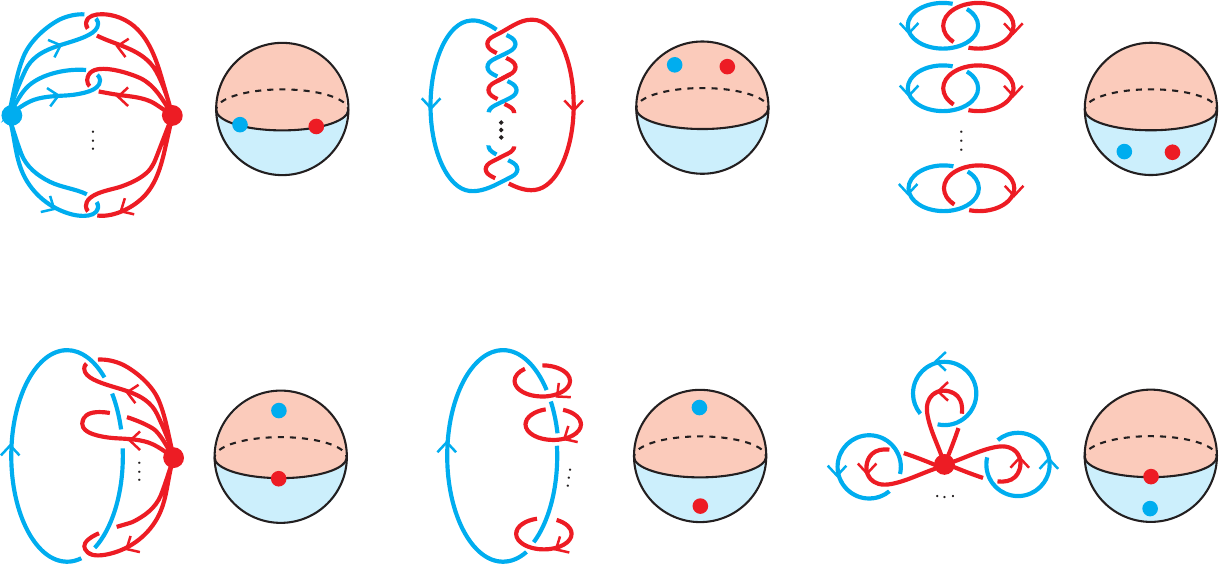}
\begin{picture}(400,0)(0,0)
\put(75,92){(a)}
\put(195,92){(b)}
\put(315,92){(c)}
\put(75,0){(d)}
\put(195,0){(e)}
\put(315,0){(f)}

\put(53,171){\footnotesize $1$}
\put(53,155){\footnotesize $2$}
\put(53,121){\footnotesize $n$}
\put(46,66){\footnotesize $1$}
\put(45,51){\footnotesize $2$}
\put(45,19){\footnotesize $n$}

\put(192,65){\small $1$}
\put(195,50){\small $2$}
\put(192,21){\small $n$}
\put(145,106){\small $n$ full twists}

\put(291,77){$1$}
\put(265,25){$2$}
\put(315,25){$n$}
\put(317,163){$1$}
\put(317,146){$2$}
\put(317,117){$n$}
\end{picture}
\caption{The preimage of two distinct points under
$\varphi_n$, according to their positions relative to $E$.
(a) Both points lie on $E$;
(b) both lie in the open northern hemisphere;
(c) both lie in the open southern hemisphere;
(d) one lies on $E$ and the other in the open
northern hemisphere;
(e) one lies in each open hemisphere;
(f) one lies on $E$ and the other in the open
southern hemisphere.}
\label{fig:preimage_varphi_n}
\end{figure}
If both points lie in the open northern hemisphere, their preimages form the torus link $T(2,2n)$.
If both lie in the open southern hemisphere, their preimages form a split union of $n$ positive Hopf links.
Near $x_S$, each pair lies in one $D_{n,j}\times S^1$.
If either point lies on $E$, its preimage contains singular points.
\end{example}

\section{Modified generalized Hopf maps}
\label{sec:modified}

\subsection{The modified map \texorpdfstring{$\widehat\varphi_2$}{hat-varphi-2}}
\label{subsec:review-hat-phi2}

The preimage configurations of a Hopfion with broken
axial symmetry reported in~\cite[Figure~6C]{TAS18},
together with the related configurations shown in
Figure~\ref{fig:RoyalSocietyFig_11_25_2026_DH}(f),
motivate the modification of $\varphi_2$ introduced
in~\cite[Section~4.2]{NHSK26}.
These configurations have Hopf invariant $-2$.
We consider their mirror images with Hopf invariant $2$. 

We recall the construction with the boundary corrections needed below.
It changes the map on $V_+$ and leaves $V_-$ fixed.
Define $\eta_-(t,e^{i\theta})=((1+t)/2)e^{i\theta}$ and $\eta_+(z)=z/2$. Note that the domain of $\eta_-$ is $[0,1]\times S^1$, and its radius must increase from $1/2$ to $1$, since $h_2$ is $0$ on the inner boundaries and $1$ on the outer boundary.

Use coordinates $(re^{i\theta_1},e^{i\theta_2})$ on $V_+$.
Let $L_1=\{0\}\times S^1$ and $L_2=\{(2e^{i\theta_1}/3,1)\mid e^{i\theta_1}\in S^1\}$.
Thus $L=L_1\sqcup L_2$ is a 
Hopf link, with $L_2$ bounding a meridian disk meeting $L_1$ once.
Take $N(L_1)=\{|z|\leq 1/3\}\times S^1$ and a small disk $B$ centred at $(2/3,1)$ in $(1/3,1)\times S^1$.
Take
$N(L_2)=
\{(re^{i\theta_1},e^{i\theta_2})\in V_+
\mid (r,e^{i\theta_2})\in B\}$.
Then $V_+\setminus\Int N(L)\cong(([1/3,1]\times S^1)\setminus\Int B)\times S^1\cong P_2\times S^1$.

Choose the product identification $\psi$ represented in Figure~16 of~\cite{NHSK26}, with second coordinate $e^{i\theta_1}$.
Let $\zeta$ be a complex coordinate on $B$,
centred at $(2/3,1)$ and compatible with
the orientation determined by the ordered coordinates
$(r,\theta_2)$, such that $B=\{|\zeta|\leq\epsilon\}$.
Take tubular coordinates $\kappa_1(z,w)=(3z,w)$ and $\kappa_2(\zeta,e^{i\theta_1})=(\zeta/\epsilon,e^{i\theta_1})$. 
Define maps $b_E \colon V_+\setminus\Int N(L)\to D^2$ and $b_N \colon N(L)\to D^2$ by
\[
\begin{aligned}
b_E&=\eta_-\circ(h_2\times\id_{S^1})\circ\tau_2^{-1}\circ\psi,\\
b_N|_{N(L_j)}&=\eta_+\circ f_1\circ\kappa_j,
\end{aligned}
\]
for $j=1,2$.  
(Here we remark that the factor $\tau_2^{-1}$ is missing from Equation~(4.7) of~\cite{NHSK26}. 
The meridional curves in its Figure~16 are sent to untwisted product curves, so the twists are not included in $\psi$.)  
The factor $\tau_2^{-1}$ supplies one twist on each inner boundary and two on the outer boundary.
Consequently, $b_E=b_N$ on $\partial N(L)$ and $b_E=f_2$ on $\partial V_+$.
Choose compatible radial collars as in Lemma~\ref{lem:cap-extension}, with $b_E=f_2$ near $\partial V_+$.
Writing $\varphi'_{2,+}=g_+\circ b_E$ and $\varphi''_{2,+}=g_+\circ b_N$, define
\[
\widehat\varphi_2(x) =
\begin{cases}
\varphi''_{2,+}(x),& x \in N(L),\\
\varphi'_{2,+}(x),& x \in V_+\setminus \Int N(L),\\
\varphi_2(x),&x \in V_-.
\end{cases}
\]

\begin{figure}[htbp]
\centering
\includegraphics[width=0.4\textwidth]{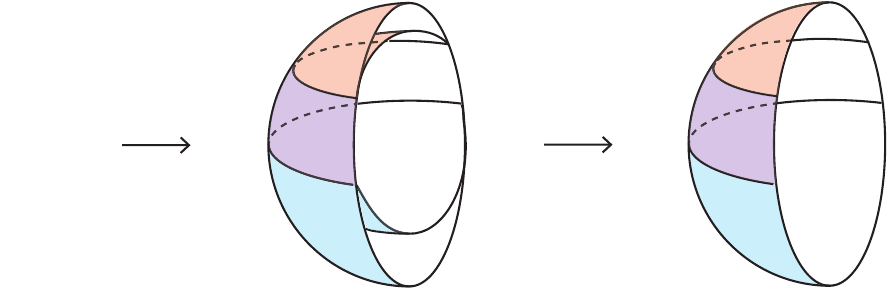}
\begin{picture}(400,0)(0,0)
\put(112,37){$S^3$}
\put(136,46){$q_{\widehat \varphi_2}$}
\put(220,46){$\overline{\widehat \varphi_2}$}
\put(177,-2){$W_{\widehat \varphi_2}$}
\put(265,-2){$S^2$}
\end{picture}
\caption{The Stein factorization of $\widehat\varphi_2$, with four disks and one annulus.}
\label{fig:stein_factorization_hat_varphi_2}
\end{figure}

\begin{proposition}
\label{prop:review-hat-phi2}
The map $\widehat\varphi_2$ belongs to $\mathcal F(S^3,S^2)$ and has Hopf invariant $2$.
Its singular set $S(\widehat\varphi_2)$ consists of two circles of ordinary indefinite fold singularities, with images the equator $E$ and 
$g_+(\eta_-(\{1/2\}\times S^1))$.
In the northern, middle, and southern regions,
regular fibres have two, one, and two components, respectively. 
Moreover, $\widehat\varphi_2^{-1}(x_N)=L$. 
The Stein factorization $W_{\widehat\varphi_2}$
is obtained by attaching two disks to each boundary
circle of an annulus.
Under the induced map
$\overline{\widehat\varphi_2} \colon 
W_{\widehat\varphi_2}\to S^2$,
the four disks are mapped homeomorphically onto
the closures of the two polar regions (two onto each),
and the annulus is mapped homeomorphically onto
the closure of the middle region
(see Figure~\ref{fig:stein_factorization_hat_varphi_2}).
\end{proposition}

\begin{proof}
The collar agreement gives smoothness, and the two critical circles come from the saddle points in the two copies of $P_2$.
The level sets give the component counts and Stein factorization.
The preimages of two distinct points in $g_-(\Int D^2)$ are unchanged, so their linking number is $2$.
\end{proof}

\begin{remark}
\label{rem:disk-interpolation}
The maps $\varphi_2$ and $\widehat\varphi_2$ agree on $V_-$ and near $\partial V_+$, and both send $V_+$ into $g_+(D^2)$.
Linear interpolation in the coordinates of $D^2$ therefore gives a smooth homotopy relative to $V_-$.
It need not preserve the singular-value set.
The homotopy in Section~\ref{subsec:explicit-homotopies}(\ref{hom:keychain}) describes that set explicitly.
\end{remark}

\begin{figure}[htbp]
\centering
\includegraphics[width=1.0\textwidth]{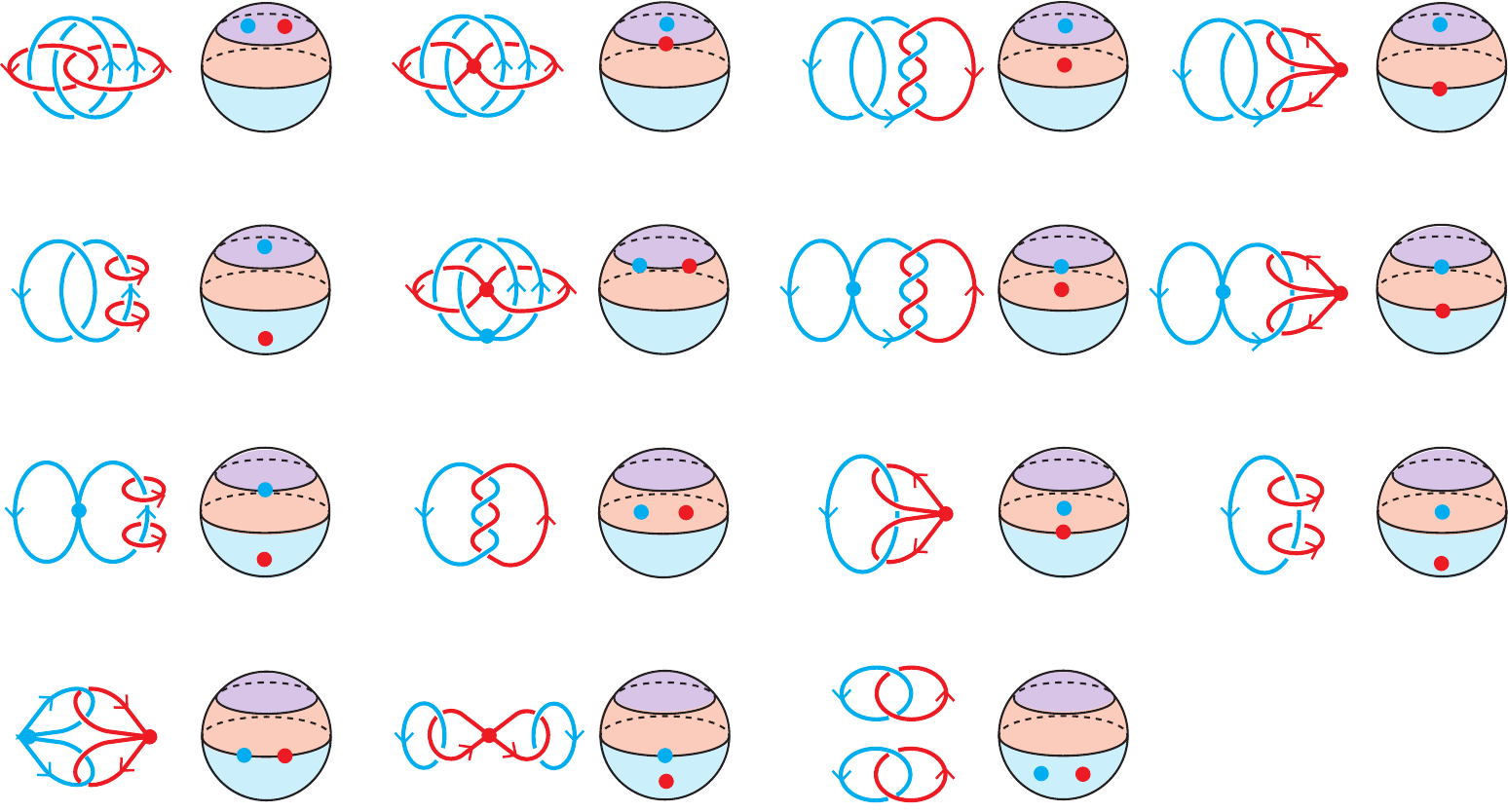}
\begin{picture}(400,0)(0,0)
\put(30,195){(a)}
\put(141,195){(b)}
\put(252,195){(c)}
\put(363,195){(d)}

\put(30,130){(e)}
\put(141,130){(f)}
\put(252,130){(g)}
\put(363,130){(h)}

\put(30,65){(i)}
\put(141,65){(j)}
\put(252,65){(k)}
\put(363,65){(l)}

\put(30,0){(m)}
\put(141,0){(n)}
\put(252,0){(o)}
\end{picture}
\caption{The preimage of two distinct points under
$\widehat\varphi_2$.
The accompanying sphere indicates the two target points.
Write $C_+$ for the northern singular-value circle,
and $R_N$, $R_M$, and $R_S$ for the three
regular-value regions from north to south.
The panels correspond to pairs of target strata as follows:
(a)--(e), $R_N$ paired with
$R_N,C_+,R_M,E,R_S$, respectively;
(f)--(i), $C_+$ paired with
$C_+,R_M,E,R_S$, respectively;
(j)--(l), $R_M$ paired with
$R_M,E,R_S$, respectively;
(m), (n), $E$ paired with
$E,R_S$, respectively;
(o), both points in $R_S$.}
\label{fig:preimage_hat_varphi_2_2}
\end{figure}

Figure~\ref{fig:preimage_hat_varphi_2_2} shows preimages of pairs of points, including cases with singular preimages. (We note that Figure~19 of~\cite{NHSK26} contains graphical inaccuracies at some crossings and in some component orientations.
The boundary maps above and the induced orientations determine the link data used here.)

\subsection{A key-chain link with prescribed boundary maps}
\label{subsec:positive-keychain}

We generalize the modified map $\widehat{\varphi}_2$ constructed in Section~\ref{subsec:review-hat-phi2} to a family of maps $\widehat{\varphi}_{n,k}$ for integers $n,k\geq2$.
Here $n$ is the Hopf invariant and $k$ is the number of components of the key-chain link. 
In particular, the case $n=k=2$ recovers the map $\widehat{\varphi}_2$ with suitable choices in the construction. 
Starting with $\varphi_n$, we leave its restriction to $V_-$ unchanged and modify its restriction to $V_+$ using a $k$-component key-chain link. 
Identify $V_+$ with $D^2\times S^1$ and write $(z,w)=(re^{i\theta_1},e^{i\theta_2})$.
Let $L_1=\{0\}\times S^1 \subset V_+$ and $N(L_1)=\{|z|\leq 1/3\}\times S^1$.
We identify $V_+\setminus\operatorname{Int}N(L_1)$ with $S^1\times A_k$, where $A_k=[1/3,1]\times S^1$, using the coordinates $(e^{i\theta_1},(r,e^{i\theta_2}))$.

For $2\leq j\leq k$, choose distinct points $a_j=(2/3,e^{i\theta_{2,j}})\in\operatorname{Int}A_k$ and pairwise disjoint small closed disks $B_j\subset\operatorname{Int}A_k$ of the same radius centred at these points.
Choose complex coordinates
$\zeta_j=\rho_je^{i\delta_j}$ on $B_j$,
centred at $a_j$ and compatible with
the orientation determined by the ordered coordinates
$(r,\theta_2)$, using the same scale for all $j$.
Under the above identification, put $L_j=S^1\times\{a_j\}$ and $N(L_j)=S^1\times B_j$.
Set $L^{(k)}=L_1\sqcup\cdots\sqcup L_k$.
Note that when $k=2$, $L^{(k)}$ is a Hopf link,
as in the construction of $\widehat{\varphi}_2$.

\begin{figure}[htbp]
\centering
\includegraphics[width=1.0\textwidth]{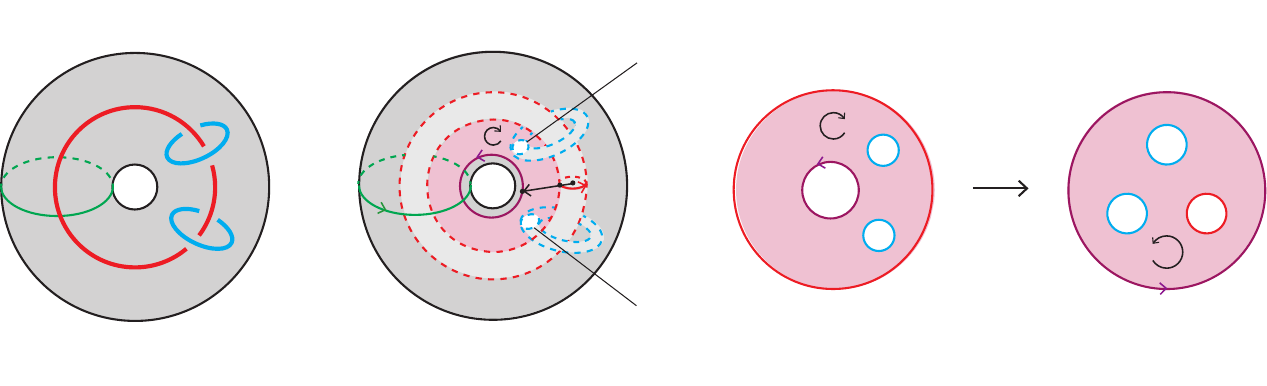}
\begin{picture}(400,0)(0,0)
\put(26,0){(a)}
\put(145,0){(b)}
\put(316,0){(c)}

\put(27,21){$V_+$}
\put(28,41){\color{red} $L_1$}
\put(50,49){\color{cyan} $L_2$}
\put(61,84){\color{cyan} $L_3$}

\put(114,21){$V_+\setminus\Int N(L^{(3)})$}
\put(112,62){\color{teal} $\theta_1$}
\put(138,91){\color{purple} $\theta_2$}
\put(147,60){\color{red} \small $F_3$}
\put(204,35){$B_2$}
\put(205,119){$B_3$}
\put(178,83){\scriptsize $0$}
\put(169,84){\scriptsize $\frac{1}{3}$}
\put(163,81){\scriptsize $1$}

\put(320,85){$\rho$}
\put(260,27){\color{red} $F_3$}
\put(372,27){\color{red} $P_3$}
\end{picture}
\caption{(a) The key-chain link
$L^{(3)}\subset V_+$. 
(b) the surface $F_3$ in the
product description of its exterior. 
(c) the orientation-preserving
diffeomorphism $\rho\colon F_3\to P_3$.}
\label{fig:solid_torus_key_chain}
\end{figure}

Put $F_k=A_k\setminus\bigcup_{j=2}^k\Int B_j$, and choose an orientation-preserving diffeomorphism $\rho \colon F_k\to P_k$ taking $\{1\}\times S^1$ to $\partial D^2$, $\{1/3\}\times S^1$ to $\partial D_{k,1}$, and $\partial B_j$ to $\partial D_{k,j}$ for $2\leq j\leq k$.
We choose $\rho$ so that the corresponding angular parameters agree on these boundary components.
Figure~\ref{fig:solid_torus_key_chain} illustrates
the key-chain link $L^{(3)}\subset V_+$, the surface $F_3$,
and the orientation-preserving diffeomorphism
$\rho \colon F_3\to P_3$.

Choose a smooth map $a_{n,k} \colon F_k\to S^1$ such that $a_{n,k}(r,e^{i\theta_2})=e^{i(n-k)\theta_2}$
on collars of $\{1\}\times S^1$ and $\{1/3\}\times S^1$, and $a_{n,k}=1$ near $\partial B_j$ for $2\leq j\leq k$.
Such a map exists because the two boundary circles $\{1\}\times S^1$ and $\{ 1/3 \}\times S^1$ have opposite induced orientations, so the prescribed boundary degrees sum to zero.

\begin{figure}[htbp]
\centering
\includegraphics[width=0.65\textwidth]{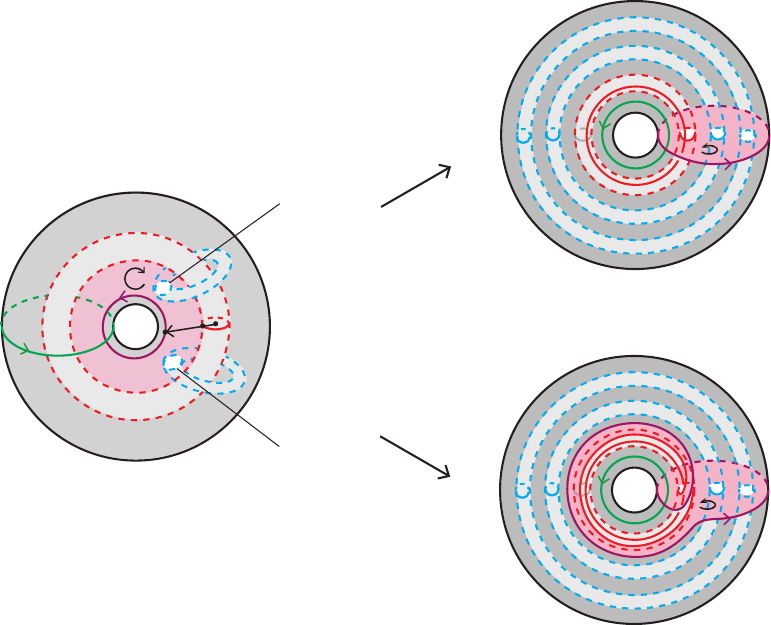}
\begin{picture}(400,0)(0,0)
\put(360,185){(a)}
\put(360,58){(b)}

\put(70,50){$V_+\setminus\Int N(L^{(3)})$}
\put(67,101){\color{teal} $\theta_1$}
\put(99,134){\color{purple} $\theta_2$}
\put(103,99){\color{red} \small $F_3$}
\put(164,72){$B_2$}
\put(164,162){$B_3$}
\put(137,124){\scriptsize $0$}
\put(127,123){\scriptsize $\frac{1}{3}$}
\put(121,122){\scriptsize $1$}

\put(196,178){$\psi_{3,3}$}
\put(196,62){$\psi_{4,3}$}

\put(272,0){$P_3 \times S^1$}
\put(272,128){$P_3 \times S^1$}

\put(320,54){\color{red} \small $P_3$}
\put(320,181){\color{red} \small $P_3$}
\end{picture}
\caption{The map $\psi_{n,k}$ for the cases
(a) $(n,k)=(3,3)$ and
(b) $(4,3)$.
The two examples have the same surface map $\rho$,
but differ in the twisting of the $S^1$-factor
determined by $a_{n,k}$.}
\label{fig:solid_torus_key_chain2}
\end{figure}

Using the identification $V_+\setminus\Int N(L^{(k)})=S^1\times F_k$, define 
$\psi_{n,k} \colon V_+\setminus\Int N(L^{(k)})\to P_k\times S^1$
by
\[
\psi_{n,k}(e^{i\theta_1},x)
=(\rho(x),a_{n,k}(x)e^{i\theta_1}).
\]
See Figure~\ref{fig:solid_torus_key_chain2}
for the cases $(n,k)=(3,3)$ and $(4,3)$.

Let $\epsilon>0$ be the common radius of the disks $B_j$, so that $B_j=\{|\zeta_j|\leq\epsilon\}$ for $2\leq j\leq k$.
Define diffeomorphisms $\kappa_j \colon N(L_j)\to D^2\times S^1$ for $1\leq j\leq k$ by
$\kappa_1(z,w)=(3zw^{n-k},w)$ and $\kappa_j(\zeta_j,e^{i\theta_1}) =(\zeta_j/\epsilon,e^{i\theta_1})$ for $2\leq j\leq k$. 
Recall the maps $\eta_-$ and $\eta_+$ defined in Section~\ref{subsec:review-hat-phi2}, and the height function $h_k$ and annulus-twist map $\tau_k$ used in the construction of $\varphi_k$.
Define
\[
b_E=\eta_-\circ(h_k\times\id_{S^1})\circ\tau_k^{-1}\circ\psi_{n,k}, \quad 
b_N|_{N(L_j)}=\eta_+\circ f_1\circ\kappa_j ~ (1\leq j\leq k).
\]
On $\partial V_+$, we have $b_E=f_n$. 
On $\partial N(L_1)$, both $b_E$ and $b_N$ equal $\frac12 e^{i(\theta_1+(n-k+1)\theta_2)}$, and on $\partial N(L_j)$ for $j\geq2$ they equal $\frac12 e^{i(\theta_1+\delta_j)}$.
Choose compatible radial collars, with $b_E=f_n$ near $\partial V_+$.
Composing $b_E$ and $b_N$ with $g_+$ and retaining $\varphi_n$ on $V_-$ defines $\widehat\varphi_{n,k}$.

\begin{proposition}
\label{prop:positive-keychain}
The map $\widehat\varphi_{n,k}$ belongs to $\mathcal F(S^3,S^2)$ and has Hopf invariant $n$. 
Its singular set $S(\widehat\varphi_{n,k})$ consists of a circle of indefinite $n$-fold singularities in $V_-$ and a circle of indefinite $k$-fold singularities in $V_+$.
Their images are $E$ and $C_+=g_+(\eta_-(\{1/2\}\times S^1))$.
In the northern, middle, and southern regions,
regular fibres have $k$, $1$, and $n$ components, respectively.
Moreover, $\widehat\varphi_{n,k}^{-1}(x_N)=L^{(k)}$.
Its Stein factorization $W_{\widehat\varphi_{n,k}}$
is obtained by attaching $k$ disks to one boundary
circle of an annulus and $n$ disks to the other.
Under the induced map
$\overline{\widehat\varphi_{n,k}} \colon 
W_{\widehat\varphi_{n,k}}\to S^2$,
the $k$ disks, the annulus, and the $n$ disks
are mapped homeomorphically onto the closures
of the northern, middle, and southern regions,
respectively.
\end{proposition}

\begin{proof}
The boundary formulas give smoothness.
The maps on $N(L_j)$ are submersions, and the critical set in the exterior is $(\tau_k^{-1}\circ\psi_{n,k})^{-1}(\{p_k\}\times S^1)$.
Its local model is~\eqref{eq:local-model} with $r=k$, and it maps once around $C_+$.
The singular circle in $V_-$ is unchanged.
The level sets of $h_k$ and $h_n$ give the component counts and Stein factorization.

The preimages of two distinct points in $g_-(\Int D^2)$ agree with those under $\varphi_n$ and have linking number $n$.
Independently, interpolation in $D^2$, as in Remark~\ref{rem:disk-interpolation}, gives $[\widehat\varphi_{n,k}]=[\varphi_n]$ by a homotopy relative to $V_-$.
\end{proof}

\begin{figure}[htbp]
\centering
\includegraphics[width=0.4\textwidth]{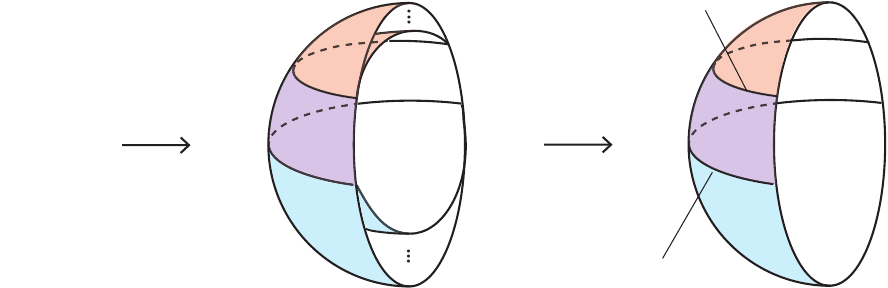}
\begin{picture}(400,0)(0,0)
\put(112,37){$S^3$}
\put(133,48){$q_{\widehat \varphi_{n,k}}$}
\put(215,46){$\overline{\widehat \varphi_{n,k}}$}
\put(175,-2){$W_{\widehat \varphi_{n,k}}$}
\put(263,-2){$S^2$}
\put(235,65){$C_+$}
\put(232,10){$E$}
\end{picture}
\caption{The Stein factorization of $\widehat\varphi_{n,k}$.}
\label{fig:stein_factorization2_hat_varphi_mn}
\end{figure}

\begin{figure}[htbp]
\centering
\includegraphics[width=0.8\textwidth]{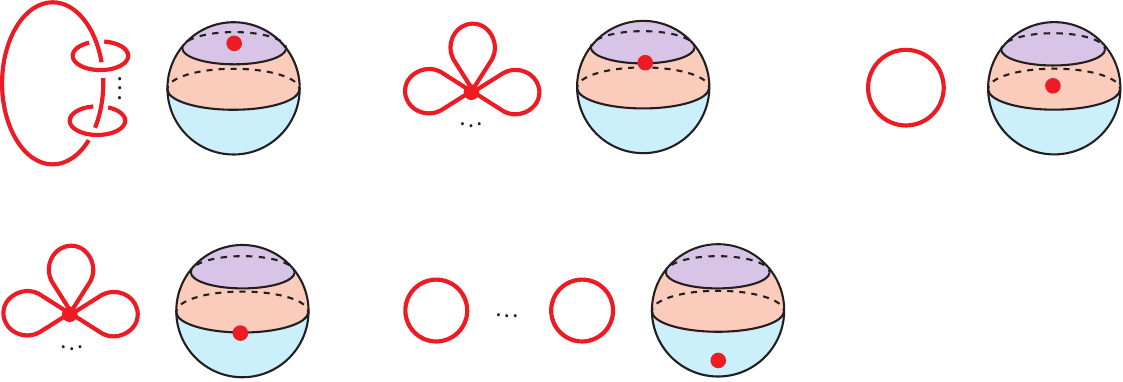}
\begin{picture}(400,0)(0,0)
\put(65,65){(a)}
\put(190,65){(b)}
\put(320,65){(c)}

\put(65,0){(d)}
\put(190,0){(e)}

\put(48,58){\small $1$}
\put(33,17){\small $2$}
\put(64,17){\small $n$}

\put(65,118){\small $1$}
\put(60,78){\small $k-1$}

\put(159,15){\small $1$}
\put(203,15){\small $n$}

\put(170,124){\small $1$}
\put(154,84){\small $2$}
\put(185,84){\small $k$}
\end{picture}
\caption{Preimages of points under
$\widehat\varphi_{n,k}$.
(a) A point in the northern regular-value region;
(b) a point on $C_+$;
(c) a point in the middle regular-value region;
(d) a point on $E$;
(e) a point in the southern regular-value region.}
\label{fig:preimage_hat_varphi_mn_1}
\end{figure}

Figure~\ref{fig:preimage_hat_varphi_mn_1} illustrates
the preimages of representative points in the three
regular-value regions and on the two singular-value
circles $C_+$ and $E$.

\begin{figure}[htbp]
\centering
\includegraphics[width=0.95\textwidth]{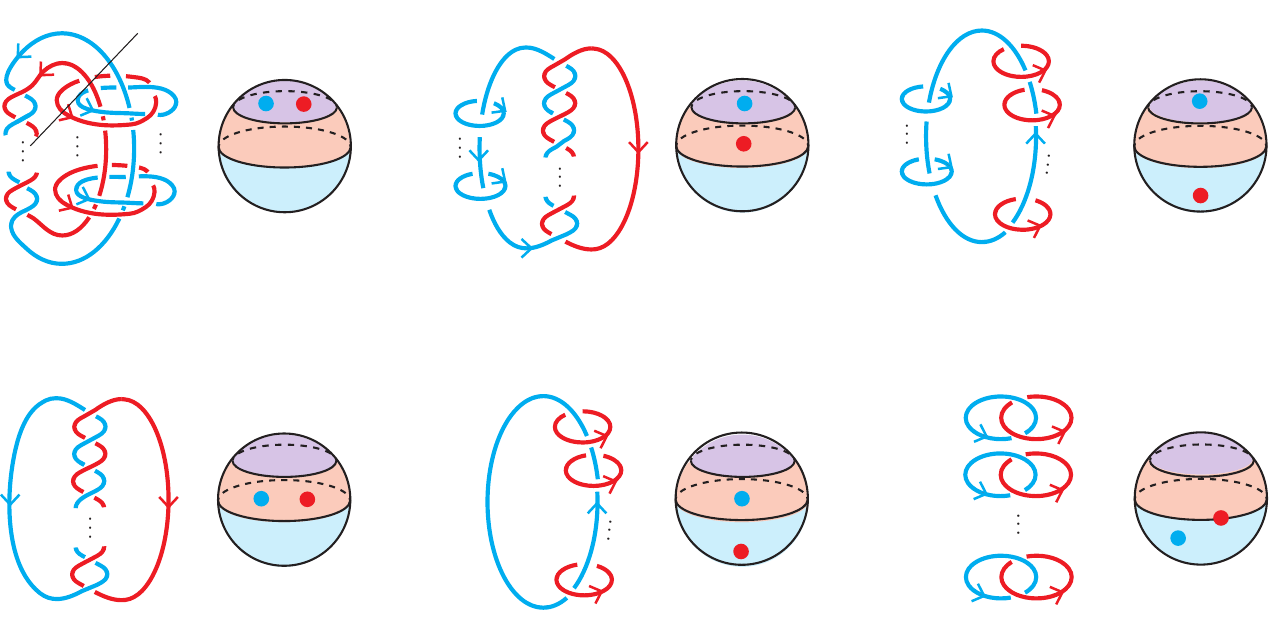}
\begin{picture}(400,0)(0,0)
\put(60,110){(a)}
\put(195,110){(b)}
\put(330,110){(c)}

\put(60,0){(d)}
\put(195,0){(e)}
\put(330,0){(f)}

\put(0,90){$n$ full twists}

\put(46,200){\small $n-k+1$ full twists}
\put(53,184){\small $1$}
\put(50,136){\small $k-1$}

\put(196,73){\small $1$}
\put(199,58){\small $2$}
\put(196,23){\small $n$}
\put(148,202){\small $n$ full twists}
\put(133,173){\small $1$}
\put(118,147){\small $k-1$}

\put(343,75){$1$}
\put(343,55){$2$}
\put(343,24){$n$}
\put(335,189){$1$}
\put(339,174){$2$}
\put(336,139){$n$}
\put(276,176){$1$}
\put(261,153){$k-1$}
\end{picture}
\caption{The preimage of two distinct regular points
under $\widehat\varphi_{n,k}$.
The panels correspond to the following pairs of
regular-value regions:
(a) northern--northern;
(b) northern--middle;
(c) northern--southern;
(d) middle--middle;
(e) middle--southern;
(f) southern--southern.}
\label{fig:preimage_hat_varphi_mn_2}
\end{figure}

Figure~\ref{fig:preimage_hat_varphi_mn_2} illustrates
the six possible configurations of preimages of
two distinct regular values under $\widehat\varphi_{n,k}$.
Configurations involving singular values can also be
depicted, but are omitted from this figure to avoid
unnecessary complexity.

\subsection{Families of height functions}
\label{subsec:height-families}

The more complex reconstructed preimages shown in
Figure~\ref{fig:RoyalSocietyFig_11_25_2026_DH}(d)
motivate the construction below.
We replace the fixed height function by a periodic family
while retaining its boundary behaviour.
After describing the resulting maps and their singularities, we illustrate the preimage configurations in
Example~\ref{ex:proposed-height-family}.

Let $P$ be a compact oriented surface with boundary.
A smooth periodic family $\{h_\theta  \colon   P\to[0,1]\}_{\theta\in\RR/2\pi\ZZ}$ is called \emph{admissible} if the following conditions hold.
\begin{enumerate}
\item\label{cond:family-boundary} 
The functions $h_\theta$ are independent of $\theta$ on a fixed collar of $\partial P$, take the constant value $0$ or $1$ on each boundary component, and have nonzero normal derivatives there.
\item\label{cond:family-critical} 
There are finitely many smooth maps $p_j  \colon  \RR/2\pi\ZZ\to\Int P$ ($j=1,\ldots,s$) such that the critical points of $h_\theta$ are precisely the distinct points $p_1(\theta),\ldots,p_s(\theta)$ for every $\theta$.
\item\label{cond:family-model} 
Put $c_j(\theta)=h_\theta(p_j(\theta))$.
For each $j$, there is an integer $r_j\geq2$ such that, near every $\theta_0$, there are local coordinates centred at $p_j(\theta)$, depending smoothly on $\theta$, in which
$h_\theta (x,y) =c_j (\theta) + \omega_{r_j}(x,y)$, where we recall that $\omega_r(x,y)=\mathrm{Re}((x+iy)^r)$.
\end{enumerate}
The integer $r_j$ is independent of $\theta$, but the coordinates need only be chosen locally in $\theta$.
Each critical point returns to itself after one turn.
The critical values need not be distinct.
Thus, the images of different components
of $S(H)$ under $H$ may intersect or
coincide along arcs. 

Define $H  \colon   P\times S^1\to[0,1]\times S^1$ by $H(x,e^{i\theta})=(h_\theta(x),e^{i\theta})$.

\begin{proposition}
\label{prop:height-family-local}
The singular set $S(H)$ is the disjoint union of the circles
$S_j=\{(p_j(\theta),e^{i\theta})\mid\theta\in\RR/2\pi\ZZ\}$, with images
$H(S_j)=\{(c_j(\theta),e^{i\theta})\mid\theta\in\RR/2\pi\ZZ\}$.
Every point of $S_j$ is an indefinite $r_j$-fold singularity.
The map $H$ is simple if and only if the critical-value graphs are pairwise disjoint.
\end{proposition}

\begin{proof}
For $v\in T_xP$ and $a\in\RR$, we have
\[
dH_{(x,e^{i\theta})}(v,a)
=\bigl((dh_\theta)_x(v)+a\partial_\theta h_\theta(x),a\bigr).
\]
Its rank is two exactly when $(dh_\theta)_x\ne0$ and one otherwise.
In the coordinates of condition~(\ref{cond:family-model}), changing the target coordinates from $(t,\theta)$ to $(\theta,t-c_j(\theta))$ gives~\eqref{eq:local-model} with $r=r_j$.
Each restriction $H|_{S_j}$ is an embedding because its second coordinate is $e^{i\theta}$.
Thus simplicity is equivalent to disjointness of the images $H(S_j)$.
\end{proof}

Let $n\geq2$, and choose an admissible family
$\mathcal H=
\{h_{n,\theta}  \colon   P_n\to[0,1]\}
_{\theta\in\RR/2\pi\ZZ}$ 
such that $h_{n,\theta}=h_n$ on fixed boundary
collars. Define
$H_n  \colon   P_n\times S^1\to[0,1]\times S^1$
by
$H_n(x,e^{i\theta})
=(h_{n,\theta}(x),e^{i\theta})$. 
In the definition of $\varphi_n$, replace
$g_0\circ(h_n\times\id_{S^1})\circ\tau_n^{-1}$
on $P_n\times S^1$ by
$g_0\circ H_n\circ\tau_n^{-1}$,
keeping the maps on $V_+$ and the solid tori
$D_{n,j}\times S^1$ unchanged.
Denote the resulting map by
$\varphi_n^{\mathcal H} \colon S^3 \to S^2$.

Let $y=g_0(v,e^{i\theta})$ with $0<v<1$.
Its entire preimage lies in $P_n\times S^1$,
and
\begin{equation}
\label{eq:family-fibre}
(\varphi_n^{\mathcal H})^{-1}(y)
=\tau_n\bigl(
H_n^{-1}((v,e^{i\theta}))
\bigr).
\end{equation}
Here $H_n^{-1}((v,e^{i\theta}))$ is the level set
$h_{n,\theta}^{-1}(v)$ embedded in the slice of
$P_n\times S^1$ with second coordinate $e^{i\theta}$.
Thus both regular and singular fibres in this region are obtained by applying $\tau_n$ to the corresponding level sets.

\begin{proposition}
\label{prop:height-family-global}
The map $\varphi_n^{\mathcal H}$ is smooth and belongs to $\mathcal F_{\mathrm{ind}}(S^3,S^2)$.
Its singular set is $\tau_n(S(H_n))$, and its singular-value set is
\[ 
\Delta(\varphi_n^{\mathcal H})
= \bigcup_{j=1}^s
\{g_0(c_j(\theta),e^{i\theta})\mid
\theta\in\RR/2\pi\ZZ\}.
\]
Its singularities and simplicity are as in Proposition~\ref{prop:height-family-local}.
It is homotopic to $\varphi_n$ relative to the union
$V_+\cup\bigcup_{j=1}^n(D_{n,j}\times S^1)$
of the unchanged solid tori and has Hopf invariant $n$.
\end{proposition}

\begin{proof}
The fixed boundary collars give smooth gluing, and Proposition~\ref{prop:height-family-local} gives the singularities after precomposition by $\tau_n^{-1}$ and postcomposition by $g_0$.
Linear interpolation between $h_n$ and $h_{n,\theta}$ gives the relative homotopy, without a claim about its intermediate singularities.
Independently, the unchanged preimages of two distinct points in $g_-(\Int D^2)$ have linking number $n$.
\end{proof}

\begin{example}
\label{ex:height-family}
Let $n\geq3$. 
We consider the admissible family
$\mathcal H=\{h_{n,\theta} \colon P_n\to[0,1]\}
_{\theta\in\RR/2\pi\ZZ}$
illustrated in Figure~\ref{fig:height_function_variation}.
\begin{figure}[htbp]
\centering
\includegraphics[width=0.6\textwidth]{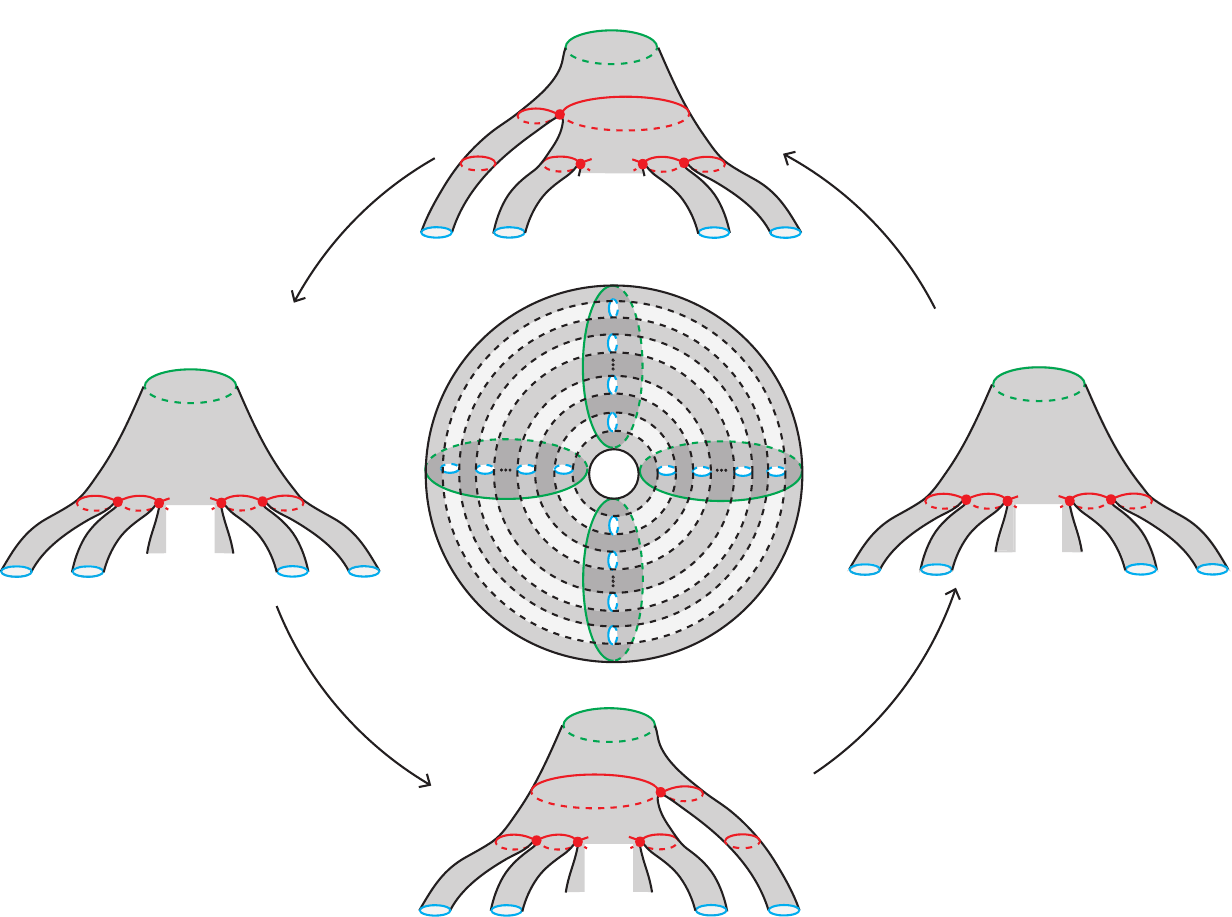}
\caption{The periodic family of height functions on $P_n$
described in Example~\ref{ex:height-family}.
The saddle with the highest critical value changes after a half-turn.
The arrows indicate the cyclic variation of the family.}
\label{fig:height_function_variation}
\end{figure}

Each $h_{n,\theta}$ has $n-1$ nondegenerate
saddle points $p_1,\ldots,p_{n-1}$.
Put $c_j(\theta)=h_{n,\theta}(p_j)$.
As shown in Figure~\ref{fig:height_function_variation},
all critical values coincide at $\theta=0,\pi$.
For $0<\theta<\pi$, we have
\[
c_1(\theta)>c_2(\theta)=\cdots=c_{n-1}(\theta),
\]
while for $\pi<\theta<2\pi$,
\[
c_1(\theta)=\cdots=c_{n-2}(\theta)
<c_{n-1}(\theta).
\]
Thus, the saddle with the highest critical value changes from $p_1$ to $p_{n-1}$ after a half-turn.

Such a family can be constructed explicitly.
First, choose a function $h^0$ on $P_n$ with $n-1$ nondegenerate saddles, all at critical value $1/2$, agreeing with $h_n$
outside a small neighbourhood of its critical point.
Choose smooth periodic functions $b_+$ and $b_-$ which are positive on $(0,\pi)$ and
$(\pi,2\pi)$, respectively, and vanish on the complementary half-circles.
Let $\chi_1$ and $\chi_{n-1}$ be smooth functions supported near $p_1$ and $p_{n-1}$, respectively, and equal to $1$ near these points.
For sufficiently small $\epsilon>0$, put
\[
h_{n,\theta}
=h^0+\epsilon b_+(\theta)\chi_1
    +\epsilon b_-(\theta)\chi_{n-1}.
\]

Since the height coordinate decreases from north to south under $g_0$, the corresponding regular fibres change their numbers of components as $1 \rightarrow 2 \rightarrow n$  for $\theta\ne0,\pi$, and directly from $1$ to $n$ for $\theta=0,\pi$.
The singular-value set of $\varphi_n^{\mathcal H}$ consists of the equator $E$ and another circle, which meet at the two points corresponding to $\theta=0,\pi$.
\end{example}

\begin{proposition}
\label{prop:family-euler}
Let $\{h_\theta\}$ be an admissible family on $P_n$, and use $p_j(\theta)$ and $r_j$ as above.
Then $\sum_{j=1}^s(r_j-1)=n-1$.
In particular, a function with only ordinary saddles has exactly $n-1$ critical points, and a function with one critical point has $r_1=n$.
\end{proposition}

\begin{proof}
Fix $\theta$.
For each $j$, write $z=x+iy$ in the local coordinates of condition~(\ref{cond:family-model}) centred at $p_j(\theta)$.
On a small coordinate disk, perturb $\mathrm{Re}(z^{r_j})$ to $\mathrm{Re}(z^{r_j}-\epsilon_jz)$.
For sufficiently small $\epsilon_j\ne0$, this has $r_j-1$ nondegenerate saddles. 
For $r_j=3$, this resolution is illustrated in Figure~\ref{fig:critical_orders}. 

\vspace{1em}
\begin{figure}[htbp]
\centering
\includegraphics[width=0.65\textwidth]{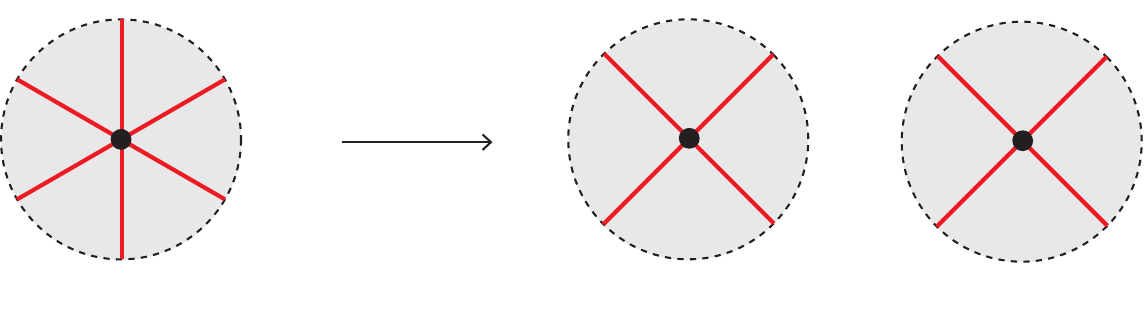}
\begin{picture}(400,0)(0,0)
\put(84,0){(a)}
\put(262,0){(b)}
\end{picture}
\caption{A schematic resolution of the critical level of
$\mathrm{Re}(z^3)$ into two ordinary saddles.
(a) The original $3$-fold saddle;
(b) the two ordinary saddles obtained by perturbation.
The contribution to the Euler characteristic is $-2$
in both cases.}
\label{fig:critical_orders}
\end{figure}
A cutoff introduces no other critical points, since the original gradient is bounded away from zero on the intervening annulus.
Separating the critical values gives a handle decomposition relative to the boundary components at value $0$, with these $1$-handles and no extrema.
Thus $1-n=\chi(P_n)=-\sum_j(r_j-1)$.
\end{proof}

Applying this perturbation to $h_n$ and keeping the resulting function independent of $\theta$ gives a map with $n-1$ ordinary indefinite fold circles whose images are disjoint latitude circles.
For this particular choice, regular fibres in the successive
regions from north to south have $1,2,\ldots,n$
components, respectively.
Indeed, resolving the critical levels gives $n-1$ changes, each by one, with total change $n-1$.
For a general admissible family, several saddles may have the same critical value and the component number need not change one at a time.

Recall that $H_n : P_n\times S^1\to[0,1]\times S^1$ is the map associated with the admissible
family $\mathcal H$ defined above.
Let $R$ be a connected component of the set of regular values of $H_n$ in $(0,1)\times S^1$.
By Ehresmann's theorem~\cite[Lemma~9.2]{KMS93}, the restriction $H_n^{-1}(R)\to R$ is a smooth fibre bundle whose fibres are disjoint unions of circles.
We show that these circles are not permuted by continuation along any closed path in $R$.

For $y=(v,e^{i\theta})\in R$, identify $H_n^{-1}(y)$ with $h_{n,\theta}^{-1}(v)$, and label each circle by the set of inner boundary components of $P_n$ enclosed by it in $D^2$.
These labels are nonempty and distinct.
Indeed, an empty label would give a disk without holes, while two distinct circles with the same label would cobound an
annulus without holes.
In either case, $h_{n,\theta}$ takes the same constant value on the boundary of the disk or annulus, and hence has an interior local extremum unless it is constant on the entire subsurface.
Both possibilities are excluded by Conditions~(\ref{cond:family-critical}) and~(\ref{cond:family-model}) in the definition of admissibility of $\mathcal H$.

Since the inner boundary components of $P_n$ are fixed, the label of each circle remains unchanged under continuation along a path in $R$.
Thus the fibre components are not permuted along any closed path.
The same conclusion holds for $\varphi_n^{\mathcal H}$, since precomposition by $\tau_n^{-1}$ and the target identification $g_0$ preserve the continuation of fibre components.
Note that this argument uses the planarity of $P_n$ and its fixed boundary components.

\begin{example}
\label{ex:proposed-height-family}
Consider the map $\varphi_n^{\mathcal H}$ associated with the family in Example~\ref{ex:height-family}.
Its singular-value set consists of two circles meeting at two points, as described above.

Figure~\ref{fig:preimages_variation} illustrates the preimages of pairs of distinct points in $S^2$ according to their positions relative to the singular-value set.
Figure~\ref{fig:stein_factorization_variation} shows the corresponding Stein factorization. 
\begin{figure}[htbp]
\centering
\includegraphics[width=0.6\textwidth]{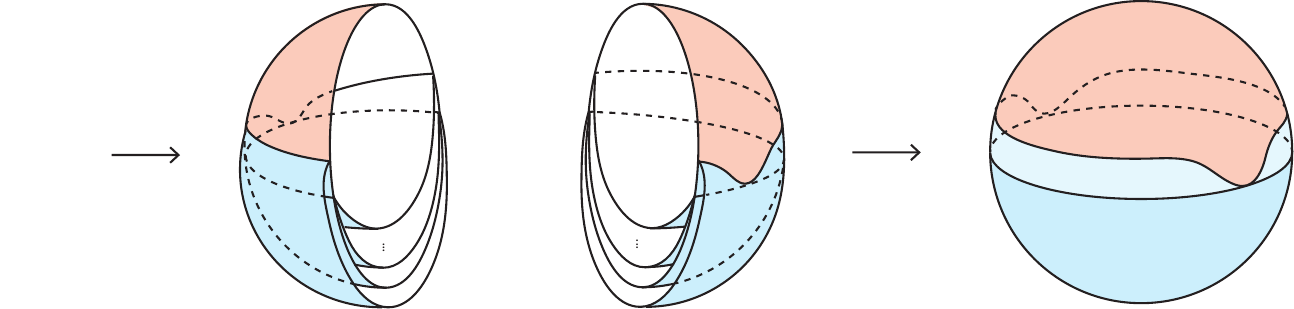}
\begin{picture}(400,0)(0,0)
\put(70,40){$S^3$}
\put(94,50){$q_{\varphi_n^{\mathcal H}}$}
\put(240,50){$\overline{\varphi_n^{\mathcal H}}$}
\put(165,-2){$W_{\varphi_n^{\mathcal H}}$}
\put(292,-2){$S^2$}
\end{picture}
\caption{The Stein factorization of the map $\varphi_n^{\mathcal H}$ associated with the family in Example~\ref{ex:height-family}.}
\label{fig:stein_factorization_variation}
\end{figure}

The number of components of a regular fibre is $1$ over the northern region, $2$ over each of the two regions between the singular-value circles, and $n$ over the southern region.
The diagrams in Figure~\ref{fig:preimages_variation} are obtained directly from~\eqref{eq:family-fibre} by drawing the corresponding level sets in the slices of $P_n\times S^1$ and applying the annulus twists constituting $\tau_n$.
The orientations are determined by the fixed orientations of the source and target.

\begin{figure}[htbp]
\centering
\includegraphics[width=1.0\textwidth]{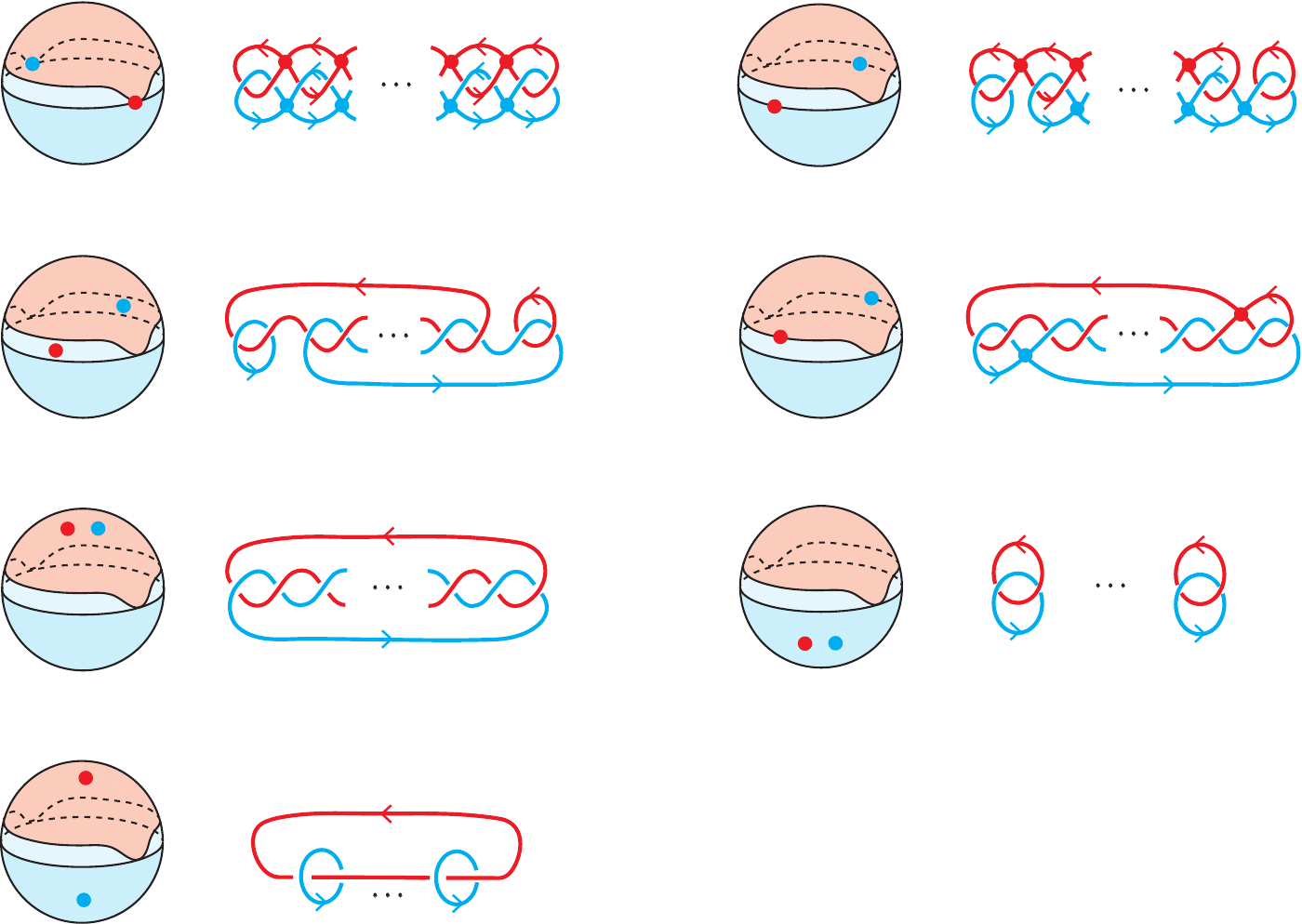}
\begin{picture}(400,0)(0,0)
\put(70,255){(a)}
\put(310,255){(b)}

\put(70,170){(c)}
\put(310,170){(d)}

\put(70,85){(e)}
\put(310,85){(f)}

\put(70,0){(g)}
\end{picture}
\caption{Preimage configurations of the map
$\varphi_n^{\mathcal H}$ associated with the family in Example~\ref{ex:height-family}.
Each panel shows two target points and their
preimages in matching colours.
(a), (b), and (d) Pairs of
points on the singular-value curves;
(c) one point in each of the two intermediate
regular-value regions;
(e) both points in the northern regular-value region;
(f) both points in the southern regular-value region;
(g) one point in each of the northern and southern regular-value regions.}
\label{fig:preimages_variation}
\end{figure}
\end{example}

\begin{remark}
\label{rem:upper-height-family}
The same height-function variation applies to the key-chain construction of Section~\ref{subsec:positive-keychain}.
Replace $h_k\times\id_{S^1}$ in the exterior of $L^{(k)}$ by an admissible family on $P_k$ agreeing with $h_k$ on fixed boundary collars, and leave the other pieces unchanged.
This gives a smooth map with Hopf invariant $n$, with additional singularities described by Proposition~\ref{prop:height-family-local}.
We do not introduce separate notation or pursue this variation here.
\end{remark}

\section{Smooth concatenations and controlled homotopies}
\label{sec:homotopies}

Electric switching can change the topology of preimages
while preserving the Hopf invariant~\cite{TAS18}.
The switching observations and preimage-link
configurations shown in
Figure~\ref{fig:RoyalSocietyFig_11_25_2026_DH}(e,f)
motivate a comparison between $\varphi_1*\varphi_1$
and $\varphi_2$, both with Hopf invariant $2$. 
More generally, we consider the continuous pinch
representative $\varphi_n^{\mathrm{pin}}$,
its smooth counterpart $\varphi_n^*$,
and $\varphi_n$ for $n\geq2$. 
The intermediate preimages during switching are not
determined by the observations.
We construct geometrically natural homotopies between
the corresponding mathematical models and describe
the changes in their singular-value sets,
Stein factorizations, and preimages.
These homotopies are not intended to describe
the physical switching dynamics.


\subsection{The pinch representative}
\label{subsec:pinch}

For $n\geq2$, choose pairwise disjoint embedded closed
balls $B_1,\ldots,B_n\subset S^3$ and put
$C=S^3\setminus\bigcup_{j=1}^n\Int B_j$. 
Collapsing $C$ to a point gives the quotient map
$q_n \colon S^3\to S^3/C\cong\bigvee_{j=1}^n S^3$.
Identify each $B_j/\partial B_j$ with a copy of $S^3$,
preserving orientation and taking the wedge point to a
fixed point $p_\infty\in\varphi_1^{-1}(x_N)$.
Define
\begin{equation}
\label{eq:pinch-model}
\varphi_n^{\mathrm{pin}}
=\Bigl(\bigvee_{j=1}^n\varphi_1\Bigr)\circ q_n.
\end{equation}
This is an $n$-fold version of the pinch construction
in~\cite[Section~4.1]{NHSK26}. 
Its Hopf invariant is $n$.
The identifications will be fixed by the ball maps
in the next subsection.
Smoothness is not part of this quotient construction.
The preimages of two distinct points other than $x_N$
form a split union of $n$ positive Hopf links.

\subsection{The smooth concatenation}
\label{subsec:ball-concatenation}

For $p_\infty\in S^3$, choose maps $c_s  :   D^3\to S^3$, $0\leq s\leq1$, with the following properties.
Each restriction to $\Int D^3$ is an orientation-preserving diffeomorphism onto $S^3\setminus\{p_\infty\}$, and $c_s(\partial D^3)=p_\infty$.
The family is continuous, is smooth for $s>0$, and every positive-order derivative of $c_s$ in target coordinates centred at $p_\infty$ vanishes on $\partial D^3$ for $s>0$. 
Such a family can be constructed by a suitable radial parametrization in stereographic coordinates. 
The map $c_0$ induces an orientation-preserving homeomorphism
$D^3/\partial D^3\cong S^3$, which is used to identify
the $n$ summands in~\eqref{eq:pinch-model}
with $S^3$.
The endpoint $c_1$ is used to define the smooth concatenation below, while the full family is used
in Section~\ref{subsec:explicit-homotopies}(\ref{hom:pinch-to-star}) to construct a homotopy from
the pinch representative to the smooth concatenation. 
Let $f,g \colon S^3\to S^2$ be smooth maps, with a chosen point over $x_N$ for each map.
Transport the corresponding maps $c_1$ to disjoint closed balls $B_f,B_g\subset S^3$ by orientation-preserving parametrizations, obtaining $c_f,c_g$.
Their \emph{smooth concatenation} is the map $f*g \colon S^3\to S^2$ defined by
\[
(f*g)(x)=
\begin{cases}
(f\circ c_f)(x),&x\in B_f,\\
(g\circ c_g)(x),&x\in B_g,\\
x_N,&x\notin\Int(B_f\cup B_g).
\end{cases}
\]
The flat boundary values give smoothness.
The map is homotopic to the corresponding pinch representative and has Hopf invariant $Q(f)+Q(g)$.
 
For $n\geq2$, write $\varphi_n^*$ for the analogous
construction using $n$ copies of $\varphi_1$ in
$n$ pairwise disjoint closed balls.
Its Hopf invariant is $n$.
Every value other than $x_N$ has an $n$-component unlink
as its preimage.
The preimages of two distinct such values form a split
union of $n$ positive Hopf links.
The complement of the ball interiors joins the punctured
fibres over $x_N$ into one connected fibre.
Thus $\Delta(\varphi_n^*)=\{x_N\}$ and
$W_{\varphi_n^*}\cong\bigvee_{j=1}^{n}S^2$.

\subsection{Homotopies and their preimages}
\label{subsec:explicit-homotopies}

We construct four homotopies between the maps from
$S^3$ to $S^2$ introduced above, and describe the changes
in their singular-value sets, Stein factorizations,
and preimages.
The first two connect $\varphi_n^{\mathrm{pin}}$ to
$\varphi_n^*$ and then to $\varphi_n$ for $n\geq2$.
We denote these homotopies by
$\Phi_t^{(1)},\ldots,\Phi_t^{(4)}$, respectively.
See~\eqref{eq:summary} for their relationship.

In several of these constructions, we use a smooth family
of maps $\kappa_s \colon S^2\to S^2$, $0\leq s\leq1$,
which collapses a closed polar disk $C\subset S^2$
to a pole $x\in\{x_N,x_S\}$.
We require $\kappa_0=\id_{S^2}$ and, for $s<1$,
$\kappa_s$ to be an orientation-preserving diffeomorphism.
At $s=1$, the map $\kappa_1$ sends $C$ to $x_N$ and
restricts to an orientation-preserving diffeomorphism
from $S^2\setminus C$ onto $S^2\setminus\{x\}$.
Such a family can be constructed by a smooth deformation
of the polar angle, keeping the longitude fixed.
The collapsed disk $C$ may be a polar cap or the complement
of the interior of a polar cap.
In each construction, we specify the collapsed region
and the regions to be kept fixed.

Let $f,g : S^3\to S^2$ be smooth maps satisfying $\kappa_1\circ f=\kappa_1\circ g$.
Then
\begin{equation}
\label{eq:common-collapse-path}
\Phi_t=
\begin{cases}
\kappa_t\circ f,&0\leq t\leq1,\\
\kappa_{2-t}\circ g,&1\leq t\leq2
\end{cases}
\end{equation}
gives a homotopy from $f$ to $g$. 
By reparametrizing time on the two intervals so that all positive-order derivatives vanish at their endpoints, we obtain a smooth homotopy.

We use the following lemma to arrange the required agreement of two maps near the preimage of a regular value.

\begin{lemma}
\label{lem:framed-cap-alignment}
Let $f,g : S^3\to S^2$ be smooth maps with a common regular value $y$.
Suppose that $f^{-1}(y)$ and $g^{-1}(y)$, equipped with
the normal framings induced by $df$ and $dg$, respectively,
are isotopic as oriented framed links.
For a sufficiently small closed disk $D$ centred at $y$, there is an ambient isotopy $\gamma_t$ of $S^3$, with $\gamma_0=\id_{S^3}$, such that $f\circ\gamma_1=g$ near $g^{-1}(D)$ and $(f\circ\gamma_1)^{-1}(D)=g^{-1}(D)$.
\end{lemma}

\begin{proof}
Product trivializations over a small disk identify each map with the normal-disk coordinate of its framed fibre.
After matching the framed cores, uniqueness of tubular neighbourhoods up to isotopy matches these projections on smaller neighbourhoods.
The isotopy extension theorem extends the adjustment to $S^3$, see~\cite[Chapter~8]{Hir76}.
Shrinking $D$ excludes further preimages by compactness.
\end{proof}

The preimage diagrams can be followed without recomputing their linking numbers.
For $s<1$ and any $y\in S^2$,
\[
(\kappa_s\circ f)^{-1}(\kappa_s(y))=f^{-1}(y).
\]
Thus target diffeomorphisms move the target points and singular values but leave the corresponding preimages unchanged.
Precomposition by a source isotopy instead gives an ambient isotopy of the preimages.
These statements apply to pairs of fibres and to singular fibres as well as regular fibres.
We therefore use the preimage descriptions and diagrams of the endpoint maps, and describe separately the fibres at the collapse time.
The Hopf invariant remains constant throughout each homotopy.

\begin{enumerate}
\renewcommand{\labelenumi}{(\arabic{enumi})}

\item\label{hom:pinch-to-star}
\textit{From $\varphi_n^{\mathrm{pin}}$ to $\varphi_n^*$.}
Let $n\geq2$, and use the disjoint balls
$B_1,\ldots,B_n$ in the definitions of
$\varphi_n^{\mathrm{pin}}$ and $\varphi_n^*$.

For $0\leq t\leq1$, transport the maps
$c_t \colon D^3\to S^3$ introduced in
Section~\ref{subsec:ball-concatenation}
to each $B_j$, obtaining maps $c_{j,t}$.
Define the homotopy $\{\Phi_t^{(1)}\}_{t\in[0,1]}$ by
\[
\Phi_t^{(1)}(x)=
\begin{cases}
(\varphi_1\circ c_{j,t})(x),&x\in B_j, ~1\leq j\leq n,\\
x_N,&x\in C,
\end{cases}
\]
where $C=S^3\setminus\bigcup_{j=1}^n\Int B_j$.
Then $\Phi_0^{(1)}=\varphi_n^{\mathrm{pin}}$
and $\Phi_1^{(1)}=\varphi_n^*$.
The homotopy is continuous and is smooth for $t>0$.

For every $0<t\leq1$, the differential of
$\Phi_t^{(1)}$ vanishes on $C$, while the
restriction to each $\Int B_j$ is a submersion.
Consequently,
\[
\Delta(\Phi_t^{(1)})=\{x_N\}.
\]
The preimage of $x_N$ is connected through $C$,
while every other fibre is an $n$-component unlink.
Thus the Stein factorization is
\[
W_{\Phi_t^{(1)}}\cong\bigvee_{j=1}^n S^2
\qquad (0\leq t\leq1),
\]
with the points over $x_N$ identified.
The preimages of two distinct points other than
$x_N$ form a split union of $n$ positive Hopf links
throughout the homotopy.

\item\label{hom:star-to-generalized}
\textit{From $\varphi_n^*$ to $\varphi_n$.}
Let $n\geq2$.
For this comparison, write
$f=\varphi_n^*$ and $g=\varphi_n$.
Their preimages of the south pole $x_S$ are framed
$n$-component unlinks,
with all framing coefficients $+1$.
Choose $\gamma_t$ and a sufficiently small closed disk
$D$ centred at $x_S$ by
Lemma~\ref{lem:framed-cap-alignment}.
Let $\kappa_1$ collapse $S^2\setminus\Int D$ to $x_N$,
with the family fixed near $x_S$.
Then we have $\kappa_1\circ f\circ\gamma_1
=\kappa_1\circ g$.
Define the homotopy
$\{\Phi_t^{(2)}\}_{t\in[0,3]}$ by
\[
\Phi_t^{(2)}=
\begin{cases}
f\circ\gamma_t,&0\leq t\leq1,\\
\kappa_{t-1}\circ f\circ\gamma_1,&1\leq t\leq2,\\
\kappa_{3-t}\circ g,&2\leq t\leq3.
\end{cases}
\]
The endpoint agreement makes this a smooth homotopy
after the stated time reparametrization.

The singular-value sets are
\[
\Delta(\Phi_t^{(2)})=
\begin{cases}
\{x_N\},&0\leq t\leq2,\\
\kappa_{3-t}(E),&2<t\leq3.
\end{cases}
\]
Thus a singular-value circle expands from $x_N$
to $E$ during the last interval. 
At $t=2$, the fibre over $x_N$ is the connected
complement of $g^{-1}(\Int D)$,
with zero differential there.
Every other fibre is an
$n$-component unlink.
The Stein factorizations are
\[
W_{\Phi_t^{(2)}}\cong
\begin{cases}
\displaystyle\bigvee_{j=1}^{n}S^2,&0\leq t\leq2,\\
W_g,&2<t\leq3.
\end{cases}
\]

Thus, as $t$ passes through $2$, the wedge point
in the Stein factorization opens into the common
branch circle of $W_{\varphi_n}$,
as illustrated in
Figure~\ref{fig:stein_star_to_signed}.

In both $W_f$ and $W_g$, the inverse image of $D$
consists of $n$ disjoint disks.
At $t=2$, the connected complement of their
interiors is collapsed to a point.
\begin{figure}[htbp]
\centering
\includegraphics[width=0.45\textwidth]{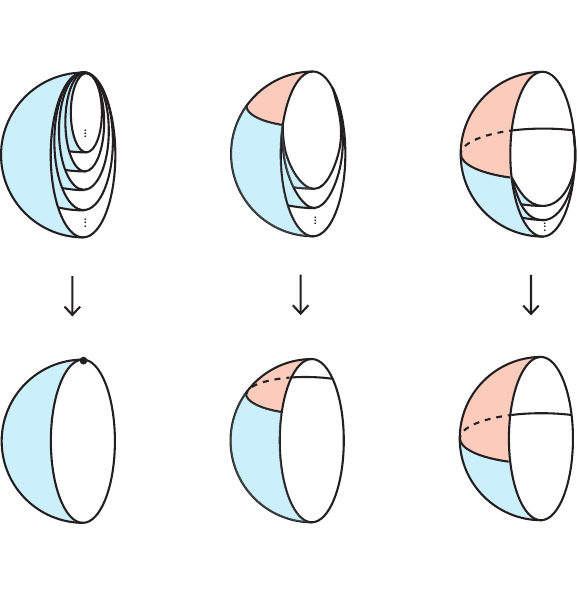}
\begin{picture}(400,0)(0,0)
\put(115,0){(a)}
\put(190,0){(b)}
\put(270,0){(c)}

\put(121,199){$W_{\varphi^*_n}$}
\put(275,199){$W_{\varphi_{n}}$}

\put(110,116){$\overline{\varphi^*_{n}}$}
\put(287,116){$\overline{\varphi_{n}}$}

\put(148,86){$\kappa_{3-t}(E)$}
\put(123,102){$x_N$}
\put(201,102){$x_N$}
\put(243,66){$E$}
\put(280,102){$x_N$}

\put(100,23){$0 \leq t \leq 2$}
\put(176,23){$2 < t < 3$}
\put(263,23){$t = 3$}
\end{picture}
\caption{
Stein factorizations during the homotopy
from $\varphi_n^*$ to $\varphi_n$.
(a) $0\leq t\leq2$, including the collapsed stage at $t=2$;
(b) $2<t<3$, when the singular-value
circle expands from $x_N$;
(c) $t=3$, corresponding to $\varphi_n$.}
\label{fig:stein_star_to_signed}
\end{figure}
For $0\leq t\leq2$, the preimages of two distinct
regular values form a split union of $n$ positive
Hopf links.
For $2<t\leq3$, the preimages are those of
$\varphi_n$, illustrated in
Figure~\ref{fig:preimage_varphi_n},
with the target points moved by $\kappa_{3-t}$.
The Hopf invariant is $n$ throughout the homotopy.

For $0\leq t\leq2$, the differential of
$\Phi_t^{(2)}$ vanishes on an open subset of $S^3$.
For $2<t\leq3$, we have
$\Phi_t^{(2)}\in\mathcal F(S^3,S^2)$.

\item\label{hom:keychain}
\textit{From $\varphi_n$ to $\widehat\varphi_{n,k}$.}
Let $n,k\geq2$.
Let $\kappa_1$ collapse the northern disk $g_+(D^2)$ to $x_N$, and choose the family
to be the identity near the equator $E$ and throughout the southern hemisphere.
Since $\varphi_n$ and $\widehat\varphi_{n,k}$ agree on $V_-$ and both map $V_+$ into $g_+(D^2)$, we have
\[
\kappa_1\circ\varphi_n
=\kappa_1\circ\widehat\varphi_{n,k}.
\]
Using~\eqref{eq:common-collapse-path} with $f=\varphi_n$ and $g=\widehat\varphi_{n,k}$, we obtain a homotopy $\{\Phi_t^{(3)}\}_{t\in[0,2]}$.

The singular-value sets are
\[
\Delta( \Phi_t^{(3)})=
\begin{cases}
E,&0\leq t<1,\\
E\cup\{x_N\},&t=1,\\
E\cup\kappa_{2-t}(C_+),&1<t\leq2,
\end{cases}
\]
where $C_+$ is the northern singular-value circle defined in Proposition~\ref{prop:positive-keychain}.
The equatorial singular circle remains fixed.

At $t=1$, the preimage of $x_N$ is the solid torus $V_+$, on which the differential
vanishes.
The Stein factorizations satisfy
\[
W_{ \Phi_t^{(3)}}\cong
\begin{cases}
W_{\varphi_n},&0\leq t\leq1,\\
W_{\widehat\varphi_{n,k}},&1<t\leq2.
\end{cases}
\]
For $t\ne1$, we have
$\Phi_t^{(3)}\in\mathcal F(S^3,S^2)$.

For $0\leq t<1$, the preimages are those of $\varphi_n$, illustrated in
Figure~\ref{fig:preimage_varphi_n}.
For $1<t\leq2$, the regular fibres in the northern, middle, and southern regions are a $k$-component key-chain link, an unknot, and an $n$-component unlink, respectively.
For $n=k=2$, these preimages are illustrated in
Figure~\ref{fig:preimage_hat_varphi_2_2}.
The changes in the Stein factorizations are illustrated in Figure~\ref{fig:stein_keychain_homotopy}.

\begin{figure}[htbp]
\centering
\includegraphics[width=0.70\textwidth]{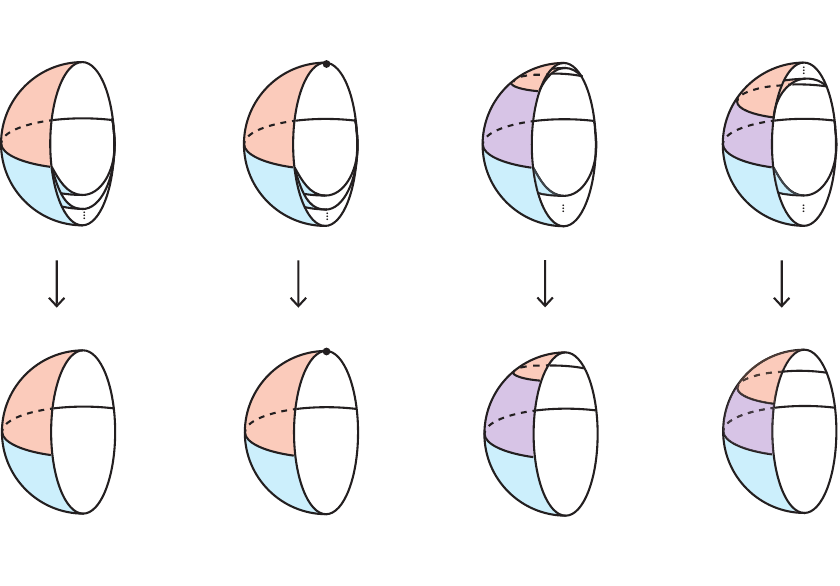}
\begin{picture}(400,0)(0,0)
\put(60,0){(a)}
\put(150,0){(b)}
\put(240,0){(c)}
\put(320,0){(d)}

\put(65,206){$W_{\varphi_n}$}
\put(320,208){$W_{\widehat\varphi_{n,k}}$}
\put(53,119){$\overline{\varphi_n}$}
\put(334,119){$\overline{\widehat\varphi_{n,k}}$}

\put(40,63){$E$}
\put(125,63){$E$}
\put(160,101){$x_N$}
\put(210,63){$E$}
\put(188,89){$\kappa_{2-t} (C_+)$}
\put(295,63){$E$}
\put(296,83){$C_+$}

\put(48,20){$0 \leq t < 1$}
\put(142,20){$t = 1$}
\put(220,20){$1 < t < 2$}
\put(316,20){$t= 2$}
\end{picture}

\caption{The key-chain modification.
The panels show
(a) the original map $\varphi_n$,
(b) the common map at $t=1$,
(c) the expansion of the northern singular-value
circle for $1<t<2$, and
(d) the modified map $\widehat\varphi_{n,k}$.
At the common map a subdisk of the northern sheet is collapsed.
The southern sheets and the equatorial singular circle remain unchanged.}
\label{fig:stein_keychain_homotopy}
\end{figure}

\item\label{hom:height-family}
\textit{From $\varphi_n$ to $\varphi_n^{\mathcal H}$.}

Let $n\geq3$, and let $\mathcal H$ be the admissible family constructed in Example~\ref{ex:height-family}.
We first split the $n$-fold critical point of $h_n$ into $n-1$ nondegenerate saddles at the same height.
We then change their critical values on the two half-turns.

Choose a coordinate $z=x+iy$ centred at the critical point of $h_n$, in which $h_n=1/2+\mathrm{Re}(z^n)$.
Take sufficiently small distinct real numbers $a_1<\cdots<a_{n-1}$, and let $A_t$ be the real polynomial determined by
\[
A_t'(u)=n\prod_{j=1}^{n-1}(u-ta_j),
\qquad A_t(0)=0,
\qquad 0\leq t\leq1.
\]
Choose a smooth function $\chi$ supported in the coordinate disk and equal to $1$ on a smaller disk
containing all the points $te^{i\pi/(2n)}a_j$.
For $0\leq t\leq1$, put
\[
h^{(t)}=h_n+\chi\,\mathrm{Re}\bigl(
i A_t(e^{-i\pi/(2n)}z)-z^n\bigr)
\]
on this coordinate disk, and put $h^{(t)}=h_n$ outside it.
Then $h^{(0)}=h_n$.
For $t>0$, the critical points of $h^{(t)}$ are $te^{i\pi/(2n)}a_j$, all with critical value $1/2$.
Since $A_t''(ta_j)\ne0$, they are nondegenerate saddles.
For sufficiently small $a_j$, no further critical points appear.
We choose $h^0=h^{(1)}$ in
Example~\ref{ex:height-family}, and label its critical points $p_j=e^{i\pi/(2n)}a_j$.

Using the functions $h_{n,\theta}$ of that example, define, for $0\leq t\leq2$,
\[
h_{n,\theta,t}=
\begin{cases}
h^{(t)},&0\leq t\leq1,\\
h^0+(t-1)(h_{n,\theta}-h^0),&1\leq t\leq2.
\end{cases}
\]
In the second interval, the designated critical values are raised simultaneously on the two half-turns.
By the choice made in Example~\ref{ex:height-family}, this does not change the local saddle models or introduce further critical points.
After a smooth reparametrization of the two intervals at their endpoints, the families
\[
\mathcal H_t=
\{h_{n,\theta,t}\}_{\theta\in\RR/2\pi\ZZ},
\qquad 0\leq t\leq2,
\]
define maps
\[
\Phi_t^{(4)}=\varphi_n^{\mathcal H_t},
\qquad 0\leq t\leq2.
\]
The family $\{\Phi_t^{(4)}\}_{t\in[0,2]}$ is a smooth homotopy from $\varphi_n$ to $\varphi_n^{\mathcal H}$.
At $t=0$, the singularities are indefinite $n$-fold singularities, and for $t>0$ they are ordinary indefinite folds.
Thus $\Phi_t^{(4)}\in\mathcal F_{\mathrm{ind}}(S^3,S^2)$ for every $0\leq t\leq2$.

For $0<t\leq1$, all $n-1$ singular circles have image the equator $E$.
The saddle points lie on the same connected level set of $h^{(t)}$ at height $1/2$, and $W_{\Phi_t^{(4)}}$ is homeomorphic to $W_{\varphi_n}$.
For $1<t\leq2$, the designated critical values move north of $E$ on the two half-turns.
Along a meridian from north to south, the numbers of components of successive regular fibres are $1$, $2$, and $n$ for $\theta\ne0,\pi$, and $1$ and $n$ for $\theta=0,\pi$.
At $t=2$, the singular-value set is the union of $E$ and a second circle meeting $E$ at the points corresponding to $\theta=0,\pi$.
The height functions and their critical values at $t=2$ are illustrated in Figure~\ref{fig:height_function_variation}.
The preimage configurations and the Stein factorization of the endpoint map are illustrated in Figures~\ref{fig:preimages_variation} and~\ref{fig:stein_factorization_variation}, respectively.
Throughout the homotopy, the fibres over the open band are given by~\eqref{eq:family-fibre}, applied to $\mathcal H_t$.

\begin{figure}[htbp]
\centering
\includegraphics[width=0.9\textwidth]{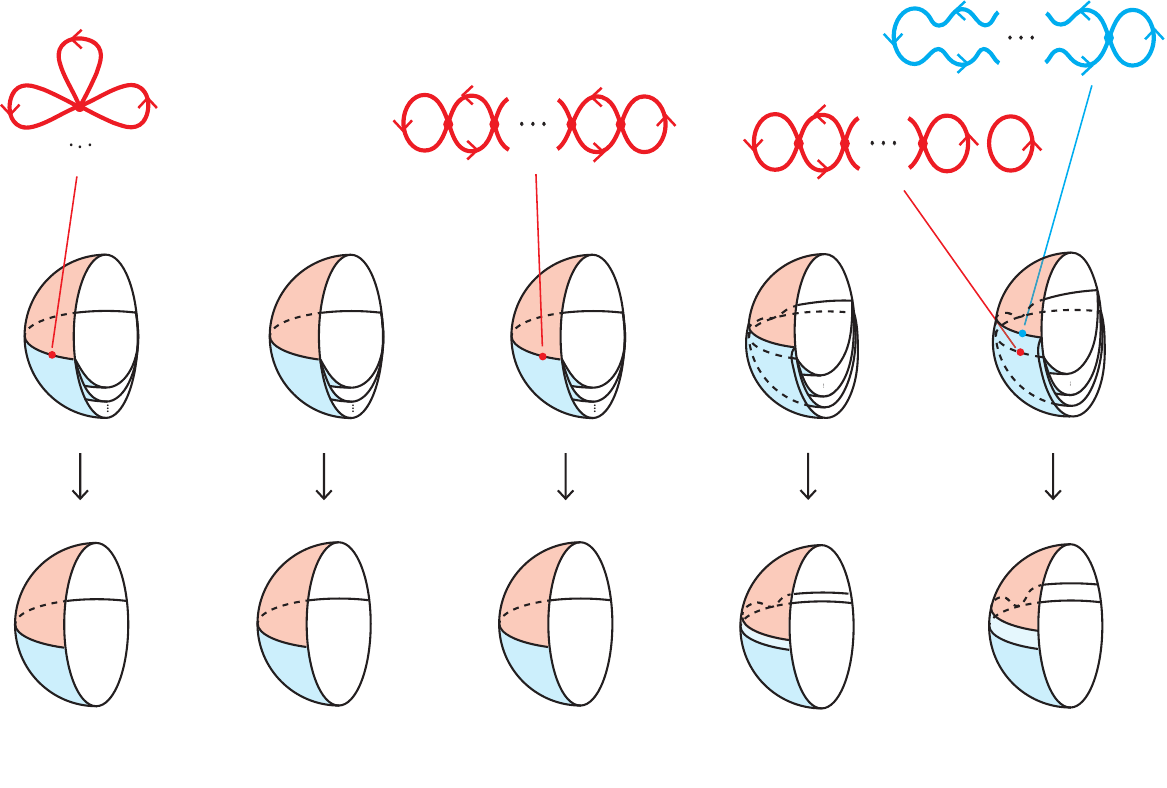}
\begin{picture}(400,0)(0,0)
\put(23,0){(a)}
\put(101,0){(b)}
\put(185,0){(c)}
\put(262,0){(d)}
\put(345,0){(e)}

\put(40,193){$W_{\varphi_n}$}
\put(326,193){$W_{\varphi_n^{\mathcal H}}$}

\put(39,113){$\overline{\varphi_n}$}
\put(336,113){$\overline{\varphi_n^{\mathcal H}}$}

\put(1,63){$E$}
\put(80,63){$E$}
\put(160,63){$E$}
\put(240,63){$E$}
\put(323,63){$E$}

\put(19,20){$ t = 0$}
\put(88,20){$0 < t < 1$}
\put(180,20){$ t = 1$}
\put(248,20){$1 < t < 2$}
\put(340,20){$t= 2$}
\end{picture}
\caption{Stein factorizations during the homotopy
from $\varphi_n$ to $\varphi_n^{\mathcal H}$.
The five panels correspond to
(a) $t=0$,
(b) $0<t<1$,
(c) $t=1$,
(d) $1<t<2$, and
(e) $t=2$. 
The $n$-fold critical point first splits into
$n-1$ nondegenerate saddles at the same height.
The designated critical values are then raised
simultaneously on the two half-turns.}
\label{fig:stein-height-homotopy}
\end{figure}

This construction applies to the family of Example~\ref{ex:height-family} with the choice of $h^0$ above and sufficiently small changes of its critical values.
It does not establish such a homotopy for an arbitrary admissible family.

\end{enumerate}

The homotopies in (\ref{hom:pinch-to-star})--(\ref{hom:keychain}) are not entirely contained in $\mathcal F_{\mathrm{ind}}(S^3,S^2)$, whereas the homotopy in (\ref{hom:height-family}) remains in this class.

These constructions provide concrete mathematical models of possible topological transitions between different preimage configurations while preserving the Hopf invariant.
The changes in their singular-value sets and Stein factorizations help us understand how these configurations are related.
Comparing their component numbers, oriented link types, and corresponding target regions with experimental reconstructions may also suggest further configurations to be explored experimentally. Furthermore, since topological solitons have been demonstrated as technologically useful constructs in mediating mechanical actuation in haptic displays and in guiding light via co-assembly with solitonic beams ~\cite{PoyNP22,PeixotoAM24}, where preimage geometry can be related to observable physical behaviour, our mathematical analyses may inform related developments in material science and engineering.

\subsection*{Acknowledgements}
Author Y.~Nozaki was supported by JSPS KAKENHI Grant Number JP23K12974.
Author Y.~Koda was supported by JSPS KAKENHI Grant Numbers JP24K06744 and JP25K24558.

This work was supported by the World Premier International Research Center Initiative Program, International Institute for Sustainability with Knotted Chiral Meta Matter (WPI-SKCM$^2$), MEXT, Japan, 
and JSPS Program for Forming Japan's Peak Research Universities (J-PEAKS) Grant Number JPJS00420230011. I.I.S. also acknowledge partial support from the US Department of Energy (DOE), Office of Basic Energy Sciences, Division of Materials Sciences and Engineering, under contract number DE-SC0019293 with the University of Colorado at Boulder.

\subsection*{Declaration of generative AI use}

During the preparation of this manuscript, ChatGPT (OpenAI) was used to assist with language editing, improving the clarity and organization of the exposition, and reviewing the presentation of mathematical arguments.
The authors reviewed and revised the suggested material and take full responsibility for the content of the manuscript.

\begingroup
\small
\let\originalthebibliography\thebibliography
\renewcommand{\thebibliography}[1]{%
  \originalthebibliography{#1}\setlength{\itemsep}{0pt}}
\bibliographystyle{unsrt}
\bibliography{references}

@article{NHSK26,
   AUTHOR = {Nozaki, Yuta and Hall, Darian and Smalyukh, Ivan I. and Koda,
              Yuya},
     TITLE = {Analysis of {H}opf solitons as generalized fold maps},
   JOURNAL = {J. Geom. Phys.},
  FJOURNAL = {Journal of Geometry and Physics},
    VOLUME = {226},
      YEAR = {2026},
     PAGES = {Paper No. 105849, 15},
      ISSN = {0393-0440,1879-1662},
   MRCLASS = {57Z05 (57R45 58K15)},
  MRNUMBER = {5064471},
       DOI = {10.1016/j.geomphys.2026.105849},
       URL = {https://doi.org/10.1016/j.geomphys.2026.105849},
}

@book {Sae04,
    AUTHOR = {Saeki, Osamu},
     TITLE = {Topology of singular fibers of differentiable maps},
    SERIES = {Lecture Notes in Mathematics},
    VOLUME = {1854},
 PUBLISHER = {Springer-Verlag, Berlin},
      YEAR = {2004},
     PAGES = {x+146},
      ISBN = {3-540-23021-1},
   MRCLASS = {58K30 (57R45 58K15)},
  MRNUMBER = {2106689},
MRREVIEWER = {J.\ M.\ Boardman},
       DOI = {10.1007/b100393},
       URL = {https://doi.org/10.1007/b100393},
}

@article{Ste49,
    AUTHOR = {Steenrod, N. E.},
     TITLE = {Cohomology invariants of mappings},
   JOURNAL = {Ann. of Math. (2)},
  FJOURNAL = {Annals of Mathematics. Second Series},
    VOLUME = {50},
      YEAR = {1949},
     PAGES = {954--988},
      ISSN = {0003-486X},
   MRCLASS = {56.0X},
  MRNUMBER = {31231},
MRREVIEWER = {S.\ Chern},
       DOI = {10.2307/1969589},
       URL = {https://doi.org/10.2307/1969589},
}

@book{KMS93,
    AUTHOR = {Ivan Kol{\'a}{\v{r}} and Peter W. Michor and Jan Slov{\'a}k},
     TITLE = {Natural operations in differential geometry},
 PUBLISHER = {Springer-Verlag, Berlin},
      YEAR = {1993},
     PAGES = {vi+434},
      ISBN = {3-540-56235-4},
   MRCLASS = {58A20 (53A55 53B05 53C05)},
  MRNUMBER = {1202431},
MRREVIEWER = {Jaime\ Mu\~noz Masqu\'e},
       DOI = {10.1007/978-3-662-02950-3},
       URL = {https://doi.org/10.1007/978-3-662-02950-3},
}

@book{Hat02,
    AUTHOR = {Hatcher, Allen},
     TITLE = {Algebraic topology},
 PUBLISHER = {Cambridge University Press, Cambridge},
      YEAR = {2002},
     PAGES = {xii+544},
      ISBN = {0-521-79160-X; 0-521-79540-0},
   MRCLASS = {55-01 (55-00)},
  MRNUMBER = {1867354},
MRREVIEWER = {Donald\ W.\ Kahn},
}

@book{Hir76,
    AUTHOR = {Hirsch, Morris W.},
     TITLE = {Differential topology},
    SERIES = {Graduate Texts in Mathematics},
    VOLUME = {No. 33},
 PUBLISHER = {Springer-Verlag, New York-Heidelberg},
      YEAR = {1976},
     PAGES = {x+221},
   MRCLASS = {57DXX (58-01)},
  MRNUMBER = {448362},
MRREVIEWER = {Ulrich\ Koschorke},
}

@article{AS17,
  author  = {Ackerman, P. J. and Smalyukh, I. I.},
  title = {Diversity of knot solitons in liquid crystals manifested by
             linking of preimages in torons and hopfions},
  journal = {Phys. Rev. X},
  volume  = {7},
  pages   = {011006},
  year    = {2017},
  doi     = {10.1103/PhysRevX.7.011006}
}

@article{TAS18,
    AUTHOR = {Tai, Jung-Shen B. and Ackerman, Paul J. and Smalyukh, Ivan I.},
     TITLE = {Topological transformations of {H}opf solitons in chiral
              ferromagnets and liquid crystals},
   JOURNAL = {Proc. Natl. Acad. Sci. USA},
  FJOURNAL = {Proceedings of the National Academy of Sciences of the United
              States of America},
    VOLUME = {115},
      YEAR = {2018},
    NUMBER = {5},
     PAGES = {921--926},
      ISSN = {0027-8424,1091-6490},
   MRCLASS = {82D30 (76A15 82D40)},
  MRNUMBER = {3763701},
       DOI = {10.1073/pnas.1716887115},
       URL = {https://doi.org/10.1073/pnas.1716887115},
}

@article{TS18,
  author  = {Tai, J.-S. B. and Smalyukh, I. I.},
  title   = {Static Hopf solitons and knotted emergent fields in
             solid-state noncentrosymmetric magnetic nanostructures},
  journal = {Phys. Rev. Lett.},
  volume  = {121},
  pages   = {187201},
  year    = {2018},
  doi     = {10.1103/PhysRevLett.121.187201}
}

@article{Sut07,
   AUTHOR = {Sutcliffe, Paul},
     TITLE = {Knots in the {S}kyrme-{F}addeev model},
   JOURNAL = {Proc. R. Soc. Lond. Ser. A Math. Phys. Eng. Sci.},
  FJOURNAL = {Proceedings of The Royal Society of London. Series A.
              Mathematical, Physical and Engineering Sciences},
    VOLUME = {463},
      YEAR = {2007},
    NUMBER = {2087},
     PAGES = {3001--3020},
      ISSN = {1364-5021,1471-2946},
   MRCLASS = {58E50 (57M25 81T99)},
  MRNUMBER = {2360187},
MRREVIEWER = {Dave\ Auckly},
       DOI = {10.1098/rspa.2007.0038},
       URL = {https://doi.org/10.1098/rspa.2007.0038},
}

@article{HSS11,
  author  = {Harland, D. and Speight, M. and Sutcliffe, P.},
  title   = {Hopf solitons and elastic rods},
  journal = {Phys. Rev. D},
  volume  = {83},
  pages   = {065008},
  year    = {2011}
}

@unpublished{HKNS202X,
  author = {Darian Hall and Holland Karaghiaulleian and Jung-Shen B. Tai and Yuya Koda
            and Yuta Nozaki and Ivan I. Smalyukh},
  title  = {Structural diversity, stability and inter-transformations
            of heliknotons with high {Hopf} index},
  note = {In preparation},
  year   = {2026}
}

@article{HTKS26,
  author  = {Hall, D. and Tai, J.-S. B. and Kauffman, L. H. and Smalyukh, I. I.},
  title   = {Fusion and fission of particle-like chiral nematic vortex knots},
  journal = {Nature Phys.},
  volume  = {22},
  pages   = {103--111},
  year    = {2026},
  doi     = {10.1038/s41567-025-03107-0}
}

@article{BupathyPRR26,
  author  = {Bupathy, A. and Hall, D. and Smalyukh, I. I. and Campos-Villalobos, G. and Subert, R. and Dijkstra, M.},
  title   = {From knots to crystals: Machine-learned potentials for self-assembling topological solitons in liquid crystals},
  journal = {Phys. Rev. Research},
  volume  = {8},
  pages   = {023235},
  year    = {2026}
}

@article{TaiNC22,
  author  = {Tai, J.-S. B. and Wu, J.-S. and Smalyukh, I. I.},
  title   = {Transformations and hopping of hopfions in bend-relaxed chiral nematics},
  journal = {Nature Commun.},
  volume  = {13},
  pages   = {2986},
  year    = {2022}
}

@article{WuLCR22,
  author  = {Wu, J.-S. and Smalyukh, I. I.},
  title   = {Topological defects and solitons in chiral liquid crystals},
  journal = {Liquid Crystal Reviews},
  volume  = {10},
  pages   = {34--68},
  year    = {2022}
}

@article{SmalyukhRPP20,
  author  = {Smalyukh, I. I.},
  title   = {Knots and other new topological effects in liquid crystals and colloids},
  journal = {Rep. Prog. Phys.},
  volume  = {83},
  pages   = {106601},
  year    = {2020}
}

@article{VoinescuPRL20,
  author  = {Voinescu, R. and Tai, J.-S. B. and Smalyukh, I. I.},
  title   = {Hopf solitons in helical and conical backgrounds of chiral magnetic solids},
  journal = {Phys. Rev. Lett.},
  volume  = {125},
  pages   = {057201},
  year    = {2020}
}

@article{TaiScience19,
  author  = {Tai, J.-S. B. and Smalyukh, I. I.},
  title   = {Three-dimensional crystals of adaptive knots},
  journal = {Science},
  volume  = {365},
  pages   = {1449--1453},
  year    = {2019}
}

@article{TaiPRL18,
  author  = {Tai, J.-S. B. and Smalyukh, I. I.},
  title   = {Static {Hopf} solitons and knotted emergent fields in solid-state chiral ferromagnetic nanostructures},
  journal = {Phys. Rev. Lett.},
  volume  = {121},
  pages   = {187201},
  year    = {2018}
}

@article{AckermanNM17,
  author  = {Ackerman, P. J. and Smalyukh, I. I.},
  title   = {Static 3D knotted solitons in fluid chiral ferromagnets and colloids},
  journal = {Nature Mater.},
  volume  = {16},
  pages   = {426--432},
  year    = {2017}
}

@article{ZhangPRL15,
  author  = {Zhang, Q. and Ackerman, P. J. and Liu, Q. and Smalyukh, I. I.},
  title   = {Ferromagnetic switching of knotted vector fields in liquid crystal colloids},
  journal = {Phys. Rev. Lett.},
  volume  = {115},
  pages   = {097802},
  year    = {2015}
}

@article{ChenPRL13,
  author  = {Chen, B. G. and Ackerman, P. J. and Alexander, G. P. and Kamien, R. D. and Smalyukh, I. I.},
  title   = {Generating the {Hopf} fibration experimentally in nematic liquid crystals},
  journal = {Phys. Rev. Lett.},
  volume  = {110},
  pages   = {237801},
  year    = {2013}
}

@article{FaddeevNature97,
  author  = {Faddeev, L. and Niemi, A. J.},
  title   = {Stable knot-like structures in classical field theory},
  journal = {Nature},
  volume  = {387},
  pages   = {58--61},
  year    = {1997}
}

@book{ShnirBook18,
  author    = {Shnir, Y. M.},
  title     = {Topological and Non-Topological Solitons in Scalar Field Theories},
  publisher = {Cambridge University Press},
  year      = {2018}
}

@article{SutcliffeRMP18,
  author  = {Sutcliffe, P.},
  title   = {Hopfions},
  journal = {Rev. Math. Phys.},
  volume  = {30},
  number  = {08},
  pages   = {1840017},
  year    = {2018},
  doi     = {10.1142/S0129055X18400172}
}

@article{SutcliffeNM17,
  author  = {Sutcliffe, P.},
  title   = {Chiral ferromagnetic fluids: Let's twist again},
  journal = {Nature Mater.},
  volume  = {16},
  number  = {4},
  pages   = {392--393},
  year    = {2017},
  doi     = {10.1038/nmat4883}
}

@article{YuAM23,
  author  = {Yu, X. and Liu, Y. and Iakoubovskii, K. and Nakajima, K. and Kanazawa, N. and Nagaosa, N. and Tokura, Y.},
  title   = {Realization and current-driven dynamics of fractional hopfions and their ensembles in a helimagnet {FeGe}},
  journal = {Adv. Mater.},
  volume  = {35},
  pages   = {2210646},
  year    = {2023}
}

@article{KasaiPRB26,
  author  = {Kasai, S. and Okumura, S. and Motome, Y.},
  title   = {Nonequilibrium dynamics of magnetic hopfions driven by spin-orbit torque},
  journal = {Phys. Rev. B},
  volume  = {113},
  number  = {13},
  pages   = {134445},
  year    = {2026}
}

@article{ShajuAPL26,
  author  = {Shaju, S. C. and Azhar, M. and Everschor-Sitte, K.},
  title   = {Hopfions in screw chiral magnets},
  journal = {APL Mater.},
  volume  = {14},
  number  = {5},
  year    = {2026}
}

@article{KnapmanPRB25,
  author  = {Knapman, R. and Azhar, M. and Pignedoli, A. and Gallard, L. and Hertel, R. and Leliaert, J. and others},
  title   = {Numerical calculation of the {Hopf} index for three-dimensional magnetic textures},
  journal = {Phys. Rev. B},
  volume  = {111},
  number  = {13},
  pages   = {134408},
  year    = {2025}
}

@article{LiNM26,
  author  = {Li, L. and Song, D. and Wang, W. and Kong, L. and Zhang, S. and Wang, N. and Zhang, S. and Tian, M. and Zang, J. and Liu, Y. and Du, H.},
  title   = {Electrically writing a magnetic heliknoton in a chiral magnet},
  journal = {Nature Mater.},
  volume  = {25},
  pages   = {950--955},
  year    = {2026},
  doi     = {10.1038/s41563-025-02450-0}
}

@article{FosterPRD11,
  author  = {Foster, D.},
  title   = {Massive {Hopfions}},
  journal = {Phys. Rev. D},
  volume  = {83},
  pages   = {085026},
  year    = {2011},
  doi     = {10.1103/PhysRevD.83.085026},
  eprint  = {1012.2595},
  archivePrefix = {arXiv}
}

@article{LukyanchukNC20,
  author        = {Luk'yanchuk, I. and Tikhonov, Y. and Razumnaya, A. and Vinokur, V. M.},
  title         = {{Hopfions} emerge in ferroelectrics},
  journal       = {Nature Commun.},
  volume        = {11},
  pages         = {2433},
  year          = {2020},
  doi           = {10.1038/s41467-020-16258-w},
  eprint        = {1907.03866},
  archivePrefix = {arXiv}
}

@article{PoyNP22,
  author  = {Poy, G. and Hess, A. J. and Seracuse, A. J. and Paul, M. and {\v{Z}}umer, S. and Smalyukh, I. I.},
  title   = {Interaction and co-assembly of optical and topological solitons},
  journal = {Nature Photon.},
  volume  = {16},
  number  = {6},
  pages   = {454--461},
  year    = {2022}
}

@article{PeixotoAM24,
  author  = {Peixoto, J. and Hall, D. and Broer, D. J. and Smalyukh, I. I. and Liu, D.},
  title   = {Mechanical actuation via homeomorphic transformations of topological solitons within polymer coatings},
  journal = {Adv. Mater.},
  volume  = {36},
  number  = {2},
  pages   = {2308425},
  year    = {2024}
}
\endgroup

\end{document}